\documentclass[11pt]{article}
\usepackage{comment}
\usepackage{url}
\usepackage{mathtools}
\usepackage{amssymb}
\usepackage{amsthm}
\usepackage{enumitem}
\usepackage{subcaption}
\usepackage{dsfont}
\usepackage{appendix}
\usepackage{color} 
\usepackage[unicode]{hyperref}
\usepackage[utf8]{inputenc}
\usepackage[T1]{fontenc}
\usepackage{graphicx}
\usepackage{geometry}
\usepackage{float}
\usepackage{bm}
\definecolor{red}{rgb}{0.7,0.15,0.15}
\definecolor{green}{rgb}{0,0.5,0}
\definecolor{blue}{rgb}{0,0,0.7}
\hypersetup{colorlinks, linkcolor={red},citecolor={green}, urlcolor={blue}}
			
\newtheorem{theorem}{Theorem}[section]

\newtheorem{corollary}[theorem]{Corollary}

\newtheorem{lemma}[theorem]{Lemma}
\newtheorem{proposition}[theorem]{Proposition}

\def \E{\mathbb{E}}
\def \F{\mathbb{F}}

\def \N{\mathbb{N}}

\def \P{\mathbb{P}}
\def \Q{\mathbb{Q}}
\def \R{\mathbb{R}}

\def\d{\mathrm{d}}

\renewcommand{\d}{\mathrm{d}}
\usepackage{amsmath, amsthm, amssymb, amsfonts} 
\usepackage{mathtools,dsfont}

\newcommand{\Pb}{\mathbb{P}}

\newcommand{\mfT}{{\mathfrak{T}}}

\newcommand{\mcA}{{\mathcal{A}}}

\newcommand{\mcF}{{\mathcal{F}}}

\newcommand{\process}[1][X]{(#1_t)_{t\in\mfT}}
\newtheorem{defi}{Definition}

\def \mcA{\mathcal{A}}

\usepackage{authblk}
\usepackage{setspace}
\usepackage{natbib}
\usepackage{tikz}
\usetikzlibrary{arrows.meta,decorations.pathreplacing,positioning}

\title{
\Large

Market Making and Informed Trading: Leakage of Information and Adverse Selection\thanks{We are grateful to participants at the XIII Bachelier World Congress of the Bachelier Finance Society at the University of Bologna, the MCF seminar in Mathematical Finance at the University of Oxford, the 2026 Oxford-Princeton Conference, and the Financial Mathematics seminar at Politecnico di Milano for their comments. We acknowledge support from the Oxford-Man Institute of Quantitative Finance.}
}

\author{\normalsize{\'Alvaro Cartea}}
\author{\normalsize{Adrien Mathieu}}
\author{\normalsize{Leandro S\'anchez-Betancourt}}
\affil{\small Mathematical Institute, University of Oxford\\
Oxford-Man Institute of Quantitative Finance, University of Oxford}

\begin{document}
\maketitle

\begin{abstract}
We characterize the equilibrium between an informed trader and a monopolist market maker who cannot distinguish informed orders from the orders of price-sensitive uninformed traders. The informed trader has private information about the drift of the asset's fundamental value, which we call the signal, and responds optimally to the quotes. The market maker anticipates this response when she sets her quotes and decides how much to pay for the signal. In equilibrium, she mitigates adverse selection costs without the signal when she skews her quotes with respect to her inventory. When she uses the signal, her quotes leak her information to the informed trader. The leak can improve his estimate and increase the market maker's adverse selection costs, and, in some cases,  the cost of the leak exceeds the benefit of better-informed quotes, so she prefers not to use the signal.

\vspace{0.7em}
\vspace{0.7em}

\noindent \emph{MSCcodes:}
93E20, 91B70, 49L20
\end{abstract}

\section{Introduction}

In modern electronic markets, the interaction between liquidity takers and market makers plays a central role in determining price dynamics, execution costs, and information dissemination. In this paper, we characterize the equilibrium between a monopolist market maker, as in \cite{glosten1989insider}, and an informed trader in a market with uninformed traders who are price sensitive and trade for exogenous liquidity reasons. The market maker cannot distinguish between informed and uninformed order flow, so she provides the same bid and ask quotes and linear liquidity schedule to all traders.\footnote{Throughout, we refer to the market maker as ``she'' and to the informed trader as ``he''.} The informed trader observes the stochastic drift of the fundamental value of the asset, which we refer to as the signal, and the market maker can pay to observe it to mitigate adverse selection costs, see \cite{glosten1985bid} and \cite{kyle1985continuous}.\\

The main contribution of this paper is that we study jointly the optimal provision of liquidity, optimal informed trading, and the economic value of information within an equilibrium framework. Most models of market making specify how order flow responds to quotes, and most models of informed trading specify the cost of liquidity. In our model, the market maker determines the cost of liquidity and
anticipates the optimal response of the informed trader. Moreover, her quotes determine the cost of trading on private information and the information available to the informed trader. Thus, the value of information for the market maker depends on how the informed trader responds to the quotes she sets when she uses the signal. Two of our main results illustrate the importance of studying these problems in equilibrium. First, the market maker can mitigate adverse selection costs without observing the signal because the inventory skew
makes it more costly for the informed trader to exploit his private information. Second, information can have no economic value for the market maker because the quotes she sets to mitigate adverse selection costs can improve the information set of the informed trader. To the best of our knowledge, ours is the first continuous-time equilibrium model to study the value of information for a market maker who cannot distinguish between informed and uninformed order flow and accounts for the private information that her quotes reveal to the informed trader.
\\

The market maker's admissible quoting strategies are linear in her inventory and in the signal when she has access to it. For each admissible quoting strategy, we characterize the informed trader's optimal trading speeds as the solution to a system of forward-backward stochastic differential equations (FBSDEs) and provide sufficient conditions for existence and uniqueness. The market maker anticipates the optimal response of the informed trader and chooses the quoting strategy that maximizes her performance criterion. In the absence of inventory penalties and inventory skew, we derive a quasi-explicit formula for the market maker's performance criterion.\\

We use the equilibrium strategies to determine the economic value of information for the market maker \citep{grossman1980impossibility,admati1986monopolistic,jaimungal2024price,barucci2026market} and define the shadow price of the signal as the maximum amount she is willing to pay to observe it. We first consider the case in which the informed trader observes the signal perfectly. Our numerical results show that the shadow price increases as the signal becomes more informative about future price movements and decreases with the inventory penalties of the market maker and of the informed trader. Higher inventory penalties for the informed trader make it more costly for him to build positions to profit from the signal, which reduces the adverse selection costs of the market maker. On the other hand, higher inventory penalties for the market maker make it more costly for her to hold the inventory generated by uninformed order flow, which reduces the benefits of using the signal to quote tighter spreads and attract more uninformed traders. Thus, the value of information for the market maker depends on the adverse selection costs she faces and on the profitability of trading with uninformed traders.\\

When the market maker does not observe the signal, she faces higher adverse selection costs if the signal becomes more informative about future price movements, see \citep{glosten1985bid}. She responds with wider spreads to mitigate these costs, but wider spreads also deter the price-sensitive uninformed traders. Our numerical results show that the reduction in adverse selection costs from wider spreads is insufficient to compensate for the higher exposure to adverse selection and the reduction in profits from trading with uninformed traders. Thus, a more informative signal reduces the performance of the market maker when she does not observe it.\\

The market maker can also skew her quotes with respect to her inventory to mitigate adverse selection costs when she does not observe the signal. In the market making literature this skew manages inventory risk \citep{avellaneda2008high,gueant2013dealing}, and here it also deters the informed trader. The inventory skew is effective because the trades of the informed trader change the inventory of the market maker. As a result, in equilibrium the market maker adjusts her quotes in a direction that makes it more costly for the informed trader to trade on the signal. Thus, the inventory skew is an imperfect substitute for the signal.\\

On the other hand, when the market maker observes the signal, she can mitigate adverse selection costs directly through the signal skew. Across the parameter configurations we consider, the optimal inventory skew is smaller when the market maker observes the signal. The optimal signal skew is largely insensitive to the inventory penalties because it prices the informed trader's valuation of the signal, which depends primarily on the dynamics of the signal. We also find that when the market maker faces inventory penalties, the half-spread and the inventory skew become close substitutes because both affect the profitability of informed trading, the volume of uninformed order flow, and the inventory that the market maker accumulates from trading with informed and uninformed traders.\\

In general, the quotes that market makers post convey information about the fundamental value of the asset \citep{rudiger2020acquires}, their inventory positions \citep{barzykin2025optimal}, their preferences, and their expectations of future price movements. In our model, the market maker reveals her private observation of the signal when she skews her quotes with respect to it. Although this information leakage does not alter the information set of the informed trader when he observes the signal perfectly, it can affect the equilibrium when he observes a noisy version of the signal, whether or not the market maker observes it perfectly. If the market maker skews her quotes with respect to her estimate of the signal, the informed trader extracts this private observation from the quotes and combines it with his own to obtain a more accurate estimate of the signal. The improvement in his estimate can expose the market maker to additional adverse selection costs. \\

In equilibrium, the market maker anticipates this information leakage when she chooses her quoting strategy and faces a trade-off between the benefits of using her private observation to mitigate adverse selection costs and the costs of revealing it to the informed trader. Our numerical results show that the market maker's willingness to pay for information decreases as the private observation of the informed trader becomes noisier. Indeed, the market maker has less incentive to acquire and impound information in her quotes to mitigate adverse selection costs, whereas the informed trader attaches greater value to the information revealed in the quotes. In the limiting case in which the informed trader does not possess private information, the shadow price of the signal is zero, even when the market maker can observe the signal perfectly. In that case, the quotes of the market maker would be the only source of information about the signal for the informed trader, and the adverse selection costs that arise from information leakage outweigh the benefits the market maker derives from better-informed quotes, so she is better off not using the signal.
\\

Our paper contributes to three strands of the literature. Closest to our work are
studies of the strategic interaction between brokers and informed traders. In
\cite{cartea2025brokers}, \cite{cartea2026nash}, and \cite{donnelly2025liquidity}, brokers
provide liquidity to informed and uninformed traders and trade in a lit market to
externalize inventory and speculate on future price movements. The brokers know the
identity of their clients and can offer bespoke quotes to informed and uninformed
traders. \cite{bergault2025mean} study a broker who provides liquidity to a large
population of informed traders and observes the trading speed of each of them. In our
model, the market maker cannot distinguish between informed and uninformed traders,
so the same quotes determine the costs of trading on private information
and the profitability of providing liquidity to price-sensitive uninformed traders.
A related information structure is that of \cite{herdegen2023liquidity}, who study
competition between dealers who quote without knowing the type of their client, but
in a one-shot game in which dealers cannot acquire information.
\\

Within this strand, several studies examine information asymmetry between brokers and their clients. In \cite{wu2024broker}, the broker filters the stochastic drift of asset prices and the authors characterize the equilibrium between the trading strategies of
the broker and of the informed trader. In \cite{aqsha2024strategic}, the broker estimates the private signal of the informed trader from his order flow, and the informed trader estimates the trading activity of the broker from market prices. In contrast, we study how the informed trader extracts information about the signal from the quotes of the
market maker and how this information leakage affects the price that the market maker is willing to pay for information. Information leakage is also central to the work of \cite{bergault2025optimal}, who study the externalization strategy of an informed broker
facing a population of uninformed traders. They show that it is optimal for the broker to conceal her private information until a deterministic time at which she reveals it. In our model, the market maker reveals information through her quotes to a trader who
already possesses private information about the signal. The informed trader uses the information revealed in the quotes to improve his estimate of the signal, which can expose the market maker to additional adverse selection costs.
\\

The strategic interaction between liquidity provision and liquidity taking is also central to the work of \cite{guo2025optimal}, who characterize the equilibrium between the quoting strategies of market makers and the trading strategies of liquidity takers, and to the work of \cite{baldacci2023mean}, who study a market maker facing a large population of strategic traders, each of whom trades on a private signal. The model of \cite{guo2025optimal} does not feature asymmetric information, and in \cite{baldacci2023mean} the market maker does not observe the signals and the strategies of the traders do not depend on her quotes. We study how information asymmetry affects the interaction between the market maker and an informed trader who responds to her quotes, and how it determines the economic value of information for the market maker. \cite{muhlekarbe2026prehedging} study how a dealer uses information about a potential trade to manage her inventory and how her pre-hedging strategy affects the execution costs of her client. \cite{baldauf2024competition} study a client who requests quotes and chooses how many dealers to contact and how much to disclose about the direction of her trade. They show that an additional dealer increases competition for the client's order but also learns that she wants to trade, which is costly for her when the dealer who loses the auction trades ahead of the dealer who wins it. They also show that the client optimally discloses no information about the direction of her trade. In both studies, information about the trading intentions of the client leaks to the dealers. In our model, the information concerns future price movements and leaks from the quotes of the market maker to the informed trader. Like the client in \cite{baldauf2024competition}, who may contact a single dealer to limit the leak, the market maker in our model may prefer not to use the signal.\\

The second strand is the extensive literature on optimal market making, including
\cite{avellaneda2008high,gueant2013dealing,cartea2020market,bergault2021closed},
together with studies of optimal trading under asymmetric or partial information, such as
\cite{chevalier2024optimal,chevalier2025optimal,barzykin2024unwinding}.
\cite{baldacci2023market} study a leader-follower problem in which an exchange designs
the incentives it offers to a market maker who provides liquidity in a lit pool and in a
dark pool, and the market maker responds with the volumes she posts in each venue. In
our model, the market maker is the leader, the follower is an informed trader, and the
object of interest is the value of information and not the design of incentives.
\cite{barzykin2025optimal} study a market maker who faces informed order flow and whose
quotes reveal the direction of her inventory, and they model the reaction of prices to
her trades and to her quotes with given functions. In the literature
on optimal execution, \cite{cartea2016incorporating} derive the strategy of an agent when
the order flow of all market participants has a permanent impact on prices, and
\cite{chen2026optimal} allow the order flow to respond to the trades of the agent. In
\cite{huang2019mean}, a large investor liquidates a position while a population of
high-frequency traders trades strategically, and in \cite{casgrain2020mean} the traders
in a large population filter latent factors and disagree on the dynamics of prices. In
the models of market making, the dependence of order flow on quotes is specified
exogenously, and in the models of optimal execution and trading games, the price
impact functions are specified exogenously. In our model, the equilibrium determines
both the order flow of the informed trader and the cost of liquidity.\\

Three studies in this strand are particularly relevant to our analysis of the value of
information. \cite{jaimungal2024price} derive the price that an investor is willing to pay for a trading signal and show that it increases with the signal-to-noise ratio and decreases with the risk aversion of the investor. In their model, the acquisition
of information does not alter the trading strategies of other market participants.
\cite{cespa2014sale} study an exchange that sells price information to liquidity providers and derive the fee that they are willing to pay for it. Their liquidity
providers are price takers and do not face a strategic informed trader. \cite{barucci2026market} characterize the value of information for a market maker who
provides liquidity to informed and uninformed traders and cannot distinguish between
their orders. The arrival rates of both types of traders depend on the quotes of the
market maker, but the authors do not model the optimal trading strategies of the
informed traders. In our model, the market maker accounts for the optimal response
of the informed trader to her quotes and for the information that her quotes reveal.
Thus, information acquired by the market maker can improve the information set of
the informed trader, which exposes the market maker to additional adverse selection
costs and reduces her willingness to pay for the signal.
\\

The third strand is the classical literature on asymmetric information in market
microstructure. In \cite{kyle1985continuous} and \cite{back1992insider}, an insider
trades strategically and competitive risk-neutral market makers set prices equal to
the expected value of the asset conditional on the order flow. In \cite{glosten1985bid},
competitive dealers set bid and ask quotes for anonymous traders who may be informed.
In these models, the trades of informed traders convey information about the value of
the asset and competition between market makers drives their expected profits to zero.
\cite{glosten1989insider} departs from competition and shows that a monopolist
specialist, who maximizes expected profits across all trades and does not need to break
even on each trade, can keep the market open when adverse selection is severe enough
to shut down a competitive market. \cite{liu2016market} and \cite{chen2025dynamic} also
study market makers with market power who face asymmetric information and inventory
risk, but the market makers do not acquire private information and the traders take
prices as given. We follow this literature and study a monopolist market maker, who
weighs her losses to the informed trader against her profits from uninformed traders
when she sets her quotes and when she decides how much to pay for the signal.\\

Other studies examine how information moves between market participants and how this
affects its value. \cite{admati1986monopolistic,admati1990direct} study a monopolist
who sells information to traders and show that the leakage of this information through
the market price dilutes its value, and removes it when the price reveals the
information fully, so the seller prefers to sell noisier signals or to sell the
information indirectly through a fund.
\cite{pinter2022information} show that dealers may offer tighter
spreads to more informed clients because the dealers benefit from the information they
extract from the orders of these clients, and \cite{indjejikian2014rational} show that
an insider may profit from leaking a noisy version of his information to another trader.
In these studies, the party that reveals information is a seller of information or an
informed trader. In our model, the market maker can acquire information directly and
uses the signal to determine the quotes she posts to all traders, so she reveals it
through her own quotes to an informed trader who uses it against her. The information
that her quotes reveal is a cost of using the signal and not a source of profit.\\

Closest to our work in this strand is \cite{rudiger2020acquires}, who study a
two-stage game in which competing market makers and a speculator decide whether to
pay for information about the value of the asset before they trade. When quotes are
observable, the information acquired by a market maker leaks to the speculator
through the quotes. This information leakage increases the adverse selection costs
of uninformed market makers, which softens price competition and increases the
incentives of market makers to acquire information. In our model, a monopolist
market maker provides liquidity continuously to informed and uninformed traders
and manages her inventory through her quoting strategy. The adverse selection costs
that arise from information leakage are borne by the market maker who acquires and
reveals the information. Thus, in contrast to the findings of
\cite{rudiger2020acquires}, information leakage reduces the incentives of the market
maker to acquire information.\\

The remainder of the paper proceeds as follows. Section \ref{sec:def} introduces the model. Section \ref{sec: optimal taking} solves the problem of the informed trader for a given quoting strategy of the market maker. Section \ref{sec: equilibrium} establishes the equilibrium between the informed trader and the market maker and derives a quasi-explicit formula for the performance criterion of the market maker in the absence of inventory penalties and inventory skew. Section \ref{sec:pricee_of_info} defines the shadow price of the signal and studies the case in which the market maker and the informed trader observe noisy versions of the signal, which allows us to describe the information leakage mechanism. Section \ref{sec: resutls} presents the numerical results. We collect proofs and model extensions in the Appendix.

\section{Model setup}
\label{sec:def}
We work in a limit order book where trading unfolds over a finite-time horizon $\mfT=[0,T]$. We fix a filtered probability space $\left(\Omega, \allowbreak\mcF, (\mcF_t)_{t\in\mfT}, \Pb \right)$ satisfying the usual conditions of right-continuity and completeness. The filtration $(\mcF_t)_{t\in\mfT}$ is the sigma-algebra generated by the Brownian motions that appear below. The market consists of an informed trader, a group of uninformed traders, and a market maker. \\

We define the functional spaces 
\begin{align*}
    &\mathbb{H}^{2,k} = \Bigg\{ \process[Y]\,: Y \text{ is } \R^k-\text{valued and } \mathcal{F}-\text{progressively measurable, with } \mathbb{E}\bigg[ \int_0^T \lVert Y_t \rVert^2 \, \d t\bigg] < \infty \Bigg\}\,,\\
    &  \mathbb{M}^{2} = \Bigg\{ \process[M] \,: M \text{ is an }(\mathcal{F},\mathbb{P})\text{-martingale, with }\, \sup_{t \in [0,T]}\mathbb{E}\Big[ M_t^2\,\Big]<\infty \Bigg\}\,,\\
    &\mathbb{S}^{2,k} = \Bigg\{\process[X]\,: X \text{ is a }\R^k-\text{valued and progressively measurable with }  \mathbb{E}\bigg[\sup_{t \in [0,T]} \lVert X_t \rVert ^2 \bigg]< \infty \Bigg\}\,.
\end{align*}

The informed trader buys and sells the asset at speed $\nu\in\mcA$, and the uninformed traders buy and sell the asset at speed $\nu^U \in \mathcal{A}$, where the admissible set of trading speeds is 
\begin{equation*}
    \mcA = \Bigg\{\nu= (\nu^+_t,\nu^-_t)_{t \in \mfT}\,: \nu^\pm \text{ is non-negative, with } \nu \in \mathbb{H}^{2,2} \Bigg\}\,.
\end{equation*}

The market maker chooses the displacements $\delta \in \mathbb{H}^{2,2}$ to post the best bid at $S_t - \delta_t^-$ and to post the best ask at $S_t+\delta_t^+$, respectively, where the fundamental price $\process[S]$  follows
\begin{equation}
    S_t = S_0 + \int_0^t\alpha_s \, \d s + \sigma^S \,W_t^S\,,
\end{equation}
and where $\process[W^S]$ is a Brownian motion and $\sigma^S > 0$. The stochastic drift or signal  $\process[\alpha]$ satisfies
\begin{equation}\label{eq:signal}
    \d \alpha_t = - \eta^\alpha \, \alpha_t \, \d t + \sigma^\alpha\,\d W_t^\alpha\,,\quad \alpha_0 =0\,,
\end{equation}
where $\sigma^\alpha > 0\,,\eta^\alpha > 0$, and $\process[W^\alpha]$ is a Brownian motion independent of $\process[W^S]$.\\

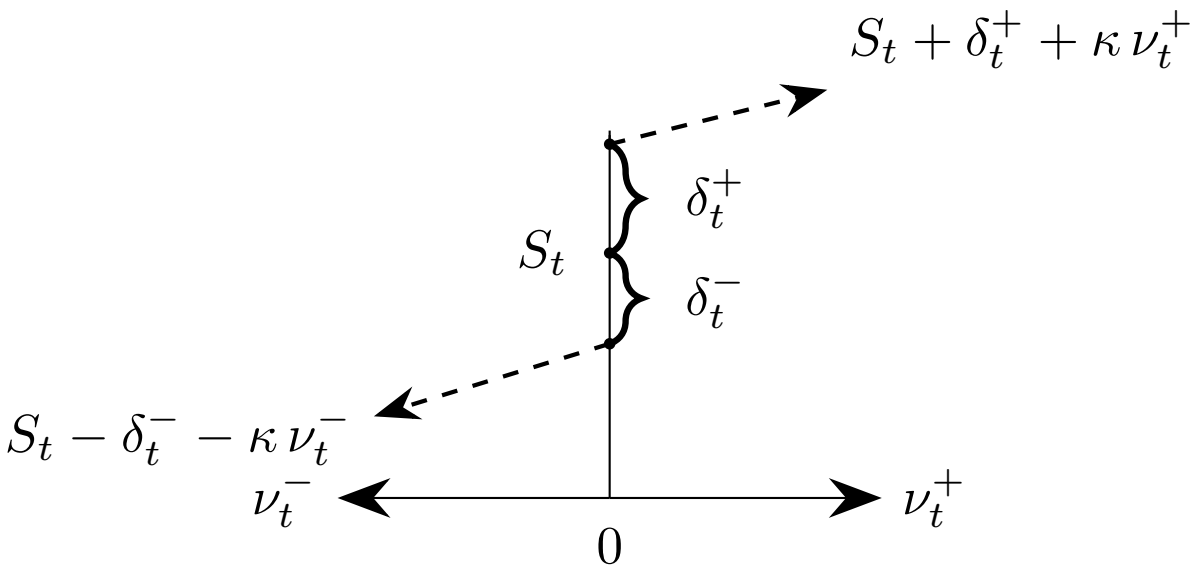
\begin{figure}
    \centering
    \begin{tikzpicture}[scale=0.6, every node/.style={font=\small}]
\centering

  \coordinate (O) at (0,0);            
  \coordinate (A) at (0,1.7);         
  \coordinate (B) at (0,2.7);    
  \coordinate (C) at (0,3.9);         
  \coordinate (Rend) at (2.4,4.5);    
  \coordinate (Lend) at (-2.6,0.9);

\draw[-{Stealth[length=3.5mm]}] (0,0) -- (3.0,0) node[right] {$\nu_t^{+}$};
\draw[-{Stealth[length=3.5mm]}] (0,0) -- (-3.0,0) node[left] {$\nu_t^{-}$};

  \draw (0,0) -- (0,4);

  \fill (A) circle (1.8pt);
  \fill (B) circle (1.8pt);
  \fill (C) circle (1.8pt);

  \node[left=4pt of B] {$S_t$};
  \node[below=2pt] at (O) {0};

  \draw[decorate, decoration={brace, amplitude=6pt}, very thick]
    (C) -- (B) node[midway,right=10pt] {$\delta_t^{+}$};
  \draw[decorate, decoration={brace, amplitude=6pt}, very thick]
    (B) -- (A) node[midway,right=10pt] {$\delta_t^{-}$};

  \draw[dashed, -{Stealth[length=3mm]}, line width=0.8pt]
    (C) -- (Rend) node[above right, align=left] {$S_t+\delta_t^{+}+\kappa\,\nu_t^{+}$};

\draw[dashed, -{Stealth[length=3mm]}, line width=0.8pt]
  (A) -- (Lend)
  node[below left, align=right, yshift=6pt] {$S_t-\delta_t^{-}-\kappa\,\nu_t^{-}$};

  \draw[dashed] (C) -- ++(0,0.15);

\end{tikzpicture}
    \caption{Bid-ask execution price schedule. The processes $\process[\nu^\pm]$ are the buying and selling trading speeds, $\process[\delta^\pm]$ are the displacements, and $\kappa$ is the slope of supply curve.  A flat supply curve (i.e., low slope $\kappa$) corresponds to a deep book while a steep supply curve means a thin book, (i.e., high slope $\kappa$).}
    \label{fig:diag}
\end{figure}

 The market maker provides the same quotes to both the informed trader and the uninformed traders because she cannot differentiate between the two. The execution prices for trading speeds $\process[\nu^\pm]$ are $S_t \pm \delta^{\pm}_t \pm \kappa\, \nu_t^\pm$. For example, when the informed trader sends buy market orders at rate $\nu^+_t\,\d t$ or sell market orders at rate $\nu^-_t\,\d t$, the informed trader pays $\nu^+_t\,{\left(S_t + \delta^+_t + \kappa\,\nu^+_t\right)}\,\d t$ to the market maker or receives $\nu^-_t\,{\left(S_t - \delta^-_t - \kappa\,\nu^-_t\right)}\,\d t$ from the market maker, see Figure \ref{fig:diag}. Thus, the execution prices consist of best bid and best ask prices $S_t + \delta_t^+$ and $S_t - \delta_t^-$, and the depth costs given by $\pm \kappa\,\nu_t^\pm$, where the parameter $\kappa \geq 0$ is the slope of the supply curve.\\

The inventory processes are given by
\begin{align}
    &Q_t^I = \int_0^t \big( \nu_s^+ - \nu_s^- \big) \, \d s\,,\qquad Q_t^U = \int_0^t \big( \nu_s^{U,+} - \nu_s^{U,-} \big) \, \d s\,,\qquad Q_t^M = - Q_t^I - Q_t^U\,, 
\end{align}
where $\process[Q^I]$ is the inventory of the informed trader, $\process[Q^U]$ is the inventory of the uninformed traders, and $\process[Q^M]$ is the inventory of the market maker. For any trading speeds and displacements,  the cash processes are
\begin{equation}
\begin{cases}
    & \d X_t^I = -(S_t+\delta_t^+ + \kappa \, \nu_t^+)\,\nu_t^+\,\d t  +(S_t-\delta_t^- - \kappa \, \nu_t^-)\,\nu_t^-\,\d t\,,\\
    & \d X_t^U = -(S_t+\delta_t^+ + \kappa \, \nu_t^{U,+})\,\nu_t^{U,+}\,\d t  +(S_t-\delta_t^- - \kappa \, \nu_t^{U,-})\,\nu_t^{U,-}\,\d t\,,\\
    & X_t^M = - X_t^I - X_t^U\,,
\end{cases}
\end{equation}
where $\process[X^I]$ is the cash of the informed trader, $\process[X^U]$ is the cash of the uninformed traders, and $\process[X^M]$ is the cash of the market maker.\\

Finally, the performance criteria of the market maker and the informed trader are given by

\begin{equation}\label{eq: performance criteria}
\begin{cases}
    J^M(\delta,\kappa;\nu) &= \mathbb{E}\Bigg[X_T^M + Q_T^M \, S_T - \xi^M \, (Q_T^M)^2 - \phi^M \, \int_0^T (Q_s^M)^2\,\d s\Bigg]\,,\vspace{0.2em}\\
    J^I(\nu;\delta,\kappa) &= \mathbb{E}\Bigg[X_T^I + Q_T^I \, S_T - \xi^I \, (Q_T^I)^2 - \phi^I \, \int_0^T (Q_s^I)^2\,\d s\Bigg]\,,
    \end{cases}
\end{equation}

where the parameters $\phi^{I,M}$ are the running inventory penalties and $\xi^{I,M}$ are the terminal inventory penalties.\\

This paper studies the leader-follower equilibrium between the market maker and the informed trader. For simplicity, we consider the set of admissible displacements $\delta$ to 
\begin{equation}
\label{eq:set_mm}
    \mathcal{A}^{MM}_\alpha = \Bigg \{\delta \in \mathbb{H}^{2,2} :  \delta_t^+ = \beta^{0} + \beta^{\alpha}\, \alpha_t - \beta^Q \, Q_t^M\, \qquad \text{and} \qquad \delta_t^- = \beta^{0} -\beta^{\alpha}\, \alpha_t + \beta^Q \, Q_t^M  \Bigg\}\,,
\end{equation}
where $\beta^{0}$, $\beta^{\alpha}$, and $\beta^Q$ are constant.\footnote{Linear strategies in the market making problem are excellent approximation of the optimal quotes. See Appendix A.7 in \cite{barucci2026market} for a robustness check that justifies this tractable modelling choice.} That is, the market maker searches over strategies that skew quotes linearly in her own inventory, to mitigate inventory risks, and that are linear in the signal, to anticipate price changes and to avoid adverse selection costs. Thus, the optimal response of the market maker is a set of functions $\big(\beta^{0},\beta^{\alpha},\beta^Q,\kappa \big)$. \\

When the market maker does not observe the signal, we set $\beta^\alpha = 0$, in which case the set of admissible displacements becomes 
\begin{equation}
\label{eq:set_mm_no_alpha}
    \mathcal{A}^{MM}_0 = \Bigg \{\delta \in \mathbb{H}^{2,2} :  \delta_t^+ = \beta^{0}  - \beta^Q \, Q_t^M\,\qquad\text{and}\qquad \delta_t^- = \beta^{0} + \beta^Q \, Q_t^M  \Bigg\}\,.
\end{equation}
Clearly, $\mathcal{A}_0^{MM} \subseteq \mathcal{A}_\alpha^{MM}$ and we remark that although the admissible set $\mathcal{A}_0^{MM}$ does not explicitly consider the signal in the displacements, the controls $\beta^{0}$ and $\beta^Q$ may depend on the law of $\alpha$. Indeed, below we show that in equilibrium, when the market maker does not directly observe $\alpha$ (i.e., does not pay to observe the signal), her optimal displacements $\delta$ depend on the law of $\alpha$ implicitly because the market maker trades with the informed trader whose trading speeds $\nu^\pm$ are a function of $\alpha$. \\

We call $\beta^{0}$ the half-spread control,\footnote{Indeed, the half-spread is given by $(\delta_t^+ +\delta_t^-)/2 = \beta^0$.} $\beta^{\alpha}$ the signal skew control, and $\beta^Q$ the inventory skew control. Finally, when $\beta^{\alpha} = 0$ we recover the Avellaneda--Stoikov linear strategies; see \cite{gueant2013dealing}. \\

\section{Optimal response of the informed trader}\label{sec: optimal taking}
In this section, we characterize the informed trader's optimal strategy for any given displacement $\delta \in \mathcal{A}^{MM}_\alpha$ and any slope $\kappa > 0$ of the supply curve. More precisely, the optimal trading speeds of the informed trader are solutions of a FBSDEs system, for which, under suitable conditions, we establish existence and uniqueness.\\

For convenience, use Itô's lemma to rewrite the performance criterion of the informed trader as 
\begin{align*}
    J^I(\nu;\delta,\kappa) = \mathbb{E}\Bigg[ &-\int_0^T ( \beta^{0} + \beta^{\alpha} \, \alpha_t - \beta^Q \, Q_t^M +\kappa\,\nu_t^+)\,\nu_t^+ \, \d t \\
    &\qquad - \int_0^T( \beta^{0} - \beta^{\alpha}\, \alpha_t +\beta^Q \, Q_t^M +\kappa\,\nu_t^-)\,\nu_t^- \, \d t +\int_0^T \alpha_t \, Q_t^I \, \d t - \xi^I \, (Q_T^I)^2 - \phi^I\, \int_0^T (Q_t^I)^2 \, \d t\Bigg]\,.
\end{align*}
Next, split $\process[Q^M]$ into $\process[Q^I]$ and $\process[Q^U]$ to obtain
\begin{align*}
     J^I(\nu;\delta,\kappa) = \mathbb{E}\Bigg[&\int_0^T -( \beta^{0} + \beta^{\alpha} \, \alpha_t + \beta^Q \, Q_t^U +\kappa\,\nu_t^+)\,\nu_t^+ \, \d t \\
     &\qquad - \int_0^T ( \beta^{0} - \beta^{\alpha} \, \alpha_t -\beta^Q \, Q_t^U +\kappa\,\nu_t^-)\,\nu_t^- \, \d t +\int_0^T\alpha_t \, Q_t^I \, \d t - \psi^I \, (Q_T^I)^2 - \phi^I\, \int_0^T (Q_t^I)^2 \, \d t\Bigg]\,,
\end{align*}
where  we used that 
\begin{equation*}
   \beta^Q\, \int_0^T  Q_t^I \, (\nu_t^+-\nu_t^- )\, \d s = \frac{\beta^Q}{2} \, (Q_T^I)^2\,\qquad \text{ and } \qquad\psi^I = \xi^I + \frac{\beta^Q}{2}  \geq 0\,.
\end{equation*}
Finally, to simplify notation, rewrite the informed trader's performance criterion as
\begin{equation}
\label{eq:perf_crit_markov}
     J^I(\nu;\delta,\kappa) = \mathbb{E}\Bigg[\int_0^T -(\Tilde{\delta}_t^+ +\kappa\,\nu_t^+)\,\nu_t^+ \, \d t - \int_0^T (\Tilde{\delta}_t^- +\kappa\,\nu_t^-)\,\nu_t^- \, \d t +\int_0^T\alpha_t \, Q_t^I \, \d t - \psi^I \, (Q_T^I)^2 - \phi^I\, \int_0^T (Q_t^I)^2 \, \d t\Bigg]\,,
\end{equation}
where 
\begin{equation}\label{eq:delta tilde}
\Tilde{\delta}_t^+ = \beta^{0} + \beta^{\alpha}\, \alpha_t + \beta^Q\,Q_t^U\,\qquad \text{and} \qquad  \Tilde{\delta}_t^- = \beta^{0} - \beta^{\alpha}\, \alpha_t - \beta^Q\,Q_t^U\,.
\end{equation}
The following definitions introduce the adjoint processes and the Hamiltonian of the system defined by \eqref{eq:perf_crit_markov}.
\begin{defi}
    Let $\process[\nu]$ be an admissible control, and let $\process[Q^I]$ be its inventory process. We call the processes $(Y_t^I,M_t^I)_{t \in \mfT}$ in $\mathbb{H}^{2,1} \times \mathbb{M}^2$ the associated adjoint processes if they solve the backward stochastic differential equation (BSDE)
    \begin{equation}
\d Y_t^I = (2 \, \phi^I \, Q_t^I - \alpha_t) \, \d t + \d M_t^I\,, \, \qquad Y_T^I = - 2 \, \psi^I \, Q_T^I \,.
\end{equation}
\end{defi}

\begin{defi}
     Let $\process[\nu]$ be an admissible control, let $\process[Q^I]$ be its inventory process, and let the processes $(Y_t^I,M_t^I)_{t \in \mfT}$ in $\mathbb{H}^{2,1} \times \mathbb{M}^2$ be the associated adjoint processes. The Hamiltonian of the system \eqref{eq:perf_crit_markov} is
      \begin{equation}
      \label{eq:hamilt}
\mathcal{H}\big(\nu_t\,,\Tilde{\delta}^\pm_t\,,Q_t^I\,, \alpha_t\,,Y_t^I \big) =  -(\Tilde{\delta}_t^+ + \kappa \, \nu^+_t)\, \nu_t^+ - (\Tilde{\delta}_t^- + \kappa \, \nu^-_t) \, \nu_t^- + (\nu_t^+ - \nu_t^-) \, Y_t^I + \alpha_t \, Q_t^I - \phi^I \, (Q_t^I)^2 \,,
 \end{equation}
 where the processes $\process[\alpha]$ and $\process[\Tilde{\delta}^\pm]$ are in \eqref{eq:signal} and \eqref{eq:delta tilde}. 
\end{defi}

From the Hamiltonian we obtain  
  \begin{equation*}
  \label{eq:partial_hamilt}
\nabla_\nu \mathcal{H}\big( \nu_t\,,\Tilde{\delta}^\pm_t\,,Q_t^I\,, \alpha_t\,,Y_t^I\big)=\begin{pmatrix}
    -(\Tilde{\delta}_t^+ + 2 \, \kappa \, \nu_t^+) + Y_t^I\\
    -(\Tilde{\delta}_t^- + 2 \, \kappa \, \nu_t^-) - Y_t^I
\end{pmatrix} \,.
\end{equation*}

The next three lemmas give useful measure theory results to prove our main theorem below. The superscript $c$ denotes the complement of the set in the space $\Omega \times \mfT$.
\begin{lemma}
\label{lemma:prop_as}
    Consider a d-dimensional stochastic process $\process[\mathbb{X}] \in \mathbb{H}^{2,d}$, a stochastic process $\process[\nu] \in \mathcal{A}$,
    and a function 
    $H :  \mathbb{R}^2_+ \times \mathbb{R}^+ \times \mathbb{R}^2_+ \times \mathbb{R}^d  \rightarrow \R\,,$
    such that

$$\forall \gamma \in \R^2_+\,, \qquad \mathbb{P} \otimes \lambda \Bigg(\bigg\{(\omega,t)\in \Omega \times \mfT \,: H \big(\gamma,t, \nu_t(\omega),\mathbb{X}_t(\omega) \big) \leq 0 \bigg\}^{c} \Bigg) = 0\,,$$  

where $\gamma \rightarrow H \big(\gamma,t, \nu_t(\omega),\mathbb{X}_t(\omega) \big)\,$
is continuous for $\P \otimes \lambda$-a.e. $(\omega,t) \in \Omega \times \mfT$. More precisely, define the set 
$$C = \Bigg \{(\omega,t)\in \Omega\times \mfT : \gamma \rightarrow H \big(\gamma,t,\nu_t(\omega),\mathbb{X}_t(\omega)\big) \text{ is continuous} \Bigg\}\,,$$
and by assumption $\mathbb{P} \otimes \lambda \big(C^c\big) = 0$. Then, 
$$\mathbb{P}\otimes \lambda \Bigg(\bigg\{(\omega,t) \in \Omega \times \mfT \,: \forall \gamma \in \R^2_+\,, H \big(\gamma,t, \nu_t(\omega),\mathbb{X}_t(\omega) \big) \leq 0 \bigg\}^{c} \Bigg)=0\,.$$

\end{lemma}
\begin{proof}
    By assumption, there exists for all $\gamma \in \mathbb{R}^2_+$ a set $$A_{\gamma}= \bigg\{(\omega,t) \in \Omega \times \mfT\,:  H \big(\gamma,t, \nu_t(\omega),\mathbb{X}_t(\omega) \big) \leq 0\bigg\}\,,$$ such that 
$\P \otimes \lambda \big(A_{\gamma}^c \big) = 0$. Next, we prove that 
    $\P \otimes \lambda (A^c) = 0$, where
    $$A= \bigcap_{\gamma \in \R^2_+} A_{\gamma}\,.$$
     First, take $\Q_+^2$, which is dense in $\R^2_+$, and let $\{ q^n\}_{n \in \N}$ be its elements. Then, by density, for all $\gamma \in \R^2_+$, there exists a subsequence $(q^{n_k})_{k\in \N}$ that converges to $\gamma$. Finally, define the set 
    $$A' = \bigcap_{n\in \mathbb{N}} A_{q^n}\,,$$

and we have $$\P \otimes \lambda (A'^c) =\P \otimes \lambda\big(\bigcup_{n \in \N}A_{q^n}^c\big)\leq \sum_{n\in \N} \P \otimes \lambda \big(A^c_{q^n} \big) = 0\,,$$
where the last equality follows by assumption. Next, prove $A' \cap C \subset A \cap C$: take $(\omega,t) \in A' \cap C$ and show that $(\omega,t) \in A_{\gamma} \cap C$ for all $\gamma \in \R^2_+$. Let $\gamma \in \R^2_+$, and by density, there exists a subsequence $(q^{n_k})_{k\in \N}$ converging to $\gamma$. By continuity of $H$ in $\gamma$ a.e., we have that 
$$H \big(\gamma,t,\nu_t(\omega), \mathbb{X}_t(\omega)\big) = \lim_{k \rightarrow\infty} H\big(q^{n_k},t,\nu_t(\omega),\mathbb{X}_t(\omega)\big)\,,$$
which implies
$$ H \big(\gamma,t, \nu_t(\omega),\mathbb{X}_t(\omega) \big) \leq 0\,,$$
so $(\omega,t) \in A_{\gamma} \cap C$. It follows that  $(\omega,t) \in A \cap C$ because the result holds for all $\gamma$. From $A' \cap C \subset A \cap C \subset A$, we have $A^c \subset A^c \cup C^c \subset A'^{c} \cup C^c$, so $\P\otimes \lambda(A^c) \leq \P \otimes \lambda(A'^c) +\P \otimes \lambda(C^c) = 0$.  Thus $\P\otimes \lambda(A^c)=0$, which concludes the proof.
\end{proof}

\begin{lemma}
\label{lemma:variational_approach}
    Consider a d-dimensional stochastic process $\process[\mathbb{X}] \in \mathbb{H}^{2,d}$, $\process[\nu] \in \mathcal{A}$, $\process[\gamma] \in \mathcal{A}$ and a function $F : \mathbb{R}_+ \times \mathbb{R}^d \times \R^2_+ \rightarrow \R$ differentiable in $\nu$. If 

\begin{equation*}
    \mathbb{E}\Bigg[\int_0^T  \langle \nabla_\nu\, F(t,\mathbb{X}_t,\nu_t)\cdot (\gamma_t - \nu_t) \rangle\, \d t \Bigg] \leq 0\,, \qquad \forall \process[\gamma]\in \mathcal{A}\,,
\end{equation*}
    then we have that $\mathbb{P} \otimes \lambda \text{ a.e.},$
        \begin{equation*}
        \langle\nabla_{\nu} F(t,\mathbb{X}_t,\nu_t) \cdot (\gamma - \nu_t)\rangle \leq 0 \,,\qquad  \forall \gamma \in \R^2_+ \,.
    \end{equation*}
\end{lemma}
\begin{proof}
        Take $\gamma \in\mathbb{R}_+^2$ and consider the set $$S_\gamma = \Big\{(\omega,t) \in \Omega \times\mfT \,, \langle \nabla_{\nu} F(t,\mathbb{X}_t,\nu_t)\cdot (\gamma - \nu_t) \rangle \leq 0 \Big\}\,.$$ 

    Define $\gamma_t = (\gamma-\nu_t) \, \mathds{1}_{S_\gamma^c} + \nu_t$ and observe that
  $\process[\gamma] \in \mathcal{A}$ and 
\begin{equation*}
    \mathbb{E}\Bigg[\int_0^T \langle \nabla_{\nu} F(t,\mathbb{X}_t,\nu_t) \cdot (\gamma_t - \nu_t) \rangle \, \d t \Bigg]  = \mathbb{E}\Bigg[\int_0^T \mathds{1}_{S_\gamma^c} \, \langle \nabla_{\nu} F(t,\mathbb{X}_t,\nu_t) \cdot (\gamma - \nu_t) \rangle \, \d t \Bigg]  \leq 0\,.
\end{equation*}
Then, we obtain
\begin{equation*}
    \mathbb{E}\Bigg[\int_0^T \mathds{1}_{S_\gamma^c} \, \langle \nabla_{\nu} F(t,\mathbb{X}_t,\nu_t) \cdot (\gamma - \nu_t) \rangle \, \d t \Bigg]  = 0\,,
\end{equation*}
so
\begin{equation*}
    \mathds{1}_{S_\gamma^c} \, \langle \nabla_{\nu} F(t,\mathbb{X}_t,\nu_t)\cdot (\gamma - \nu_t) \rangle = 0 \,, \qquad \mathbb{P}\otimes \lambda \, \text{ a.e.}\,,
\end{equation*}
and $\P\otimes \lambda(S_\gamma^c) = 0$ for all $\gamma \in \R^2_+$. Finally, define $H(\gamma,t,\mathbb{X}_t,\nu_t) = \langle \nabla_{\nu} F(t,\mathbb{X}_t,\nu_t)\cdot (\gamma - \nu_t) \rangle $ and use Lemma \ref{lemma:prop_as} to conclude the proof.
\end{proof}

\begin{lemma}
\label{lemma:equivalence}
Let $\mathcal{H}$ be the Hamiltonian of the problem in \eqref{eq:perf_crit_markov}. These two statements
        \begin{equation}
        \label{eq:i}
       (i)\qquad\mathbb{P} \otimes \lambda \text{ a.e.}  \,,\qquad \langle \nabla_{\nu} \mathcal{H}\big(\nu_t\,,\Tilde{\delta}^\pm_t\,,Q_t^I\,, \alpha_t\,,Y_t^I \big) \cdot \big(\gamma - \nu_t \big) \rangle \leq 0 \,,  \qquad \forall \gamma \in \mathbb{R}_+^2 \,,
    \end{equation}
    and 
        \begin{equation}
        \label{eq:ii}
       (ii)\qquad \mathbb{P} \otimes \lambda \text{ a.e.}  \,,\qquad 
        \partial_{\nu^\pm} \mathcal{H}\big(\nu_t\,,\Tilde{\delta}^\pm_t\,,Q_t^I\,, \alpha_t\,,Y_t^I \big) \, \big(\gamma^\pm - \nu_t^\pm \big) \leq 0 \,,\qquad \forall \gamma^\pm \in \mathbb{R}_+\,,
    \end{equation}
    are equivalent.
\end{lemma}
\begin{proof}
It is straightforward to prove (ii) $\Rightarrow$ (i). We prove by contradiction that (i) $\Rightarrow$ (ii). Suppose that there exists a set $A$ such that $\mathbb{P}\otimes \lambda (A) > 0$, where for all $(\omega,t) \in A$ there exists  $\gamma^\pm \in \R_+$ such that 
\begin{equation}
\label{eq:form1}
\partial_{\nu^+} \mathcal{H}\big(\nu_t(\omega)\,,\Tilde{\delta}^\pm_t(\omega)\,,Q_t^I(\omega)\,, \alpha_t(\omega)\,,Y_t^I(\omega) \big) \, \big(\gamma^+ - \nu_t^+(\omega) \big) > 0\,,
\end{equation}
or 
\begin{equation}
\label{eq:form2}
\partial_{\nu^-} \mathcal{H}\big(\nu_t(\omega)\,,\Tilde{\delta}^\pm_t(\omega)\,,Q_t^I(\omega)\,, \alpha_t(\omega)\,,Y_t^I(\omega) \big) \, \big(\gamma^- - \nu_t^-(\omega) \big) > 0\,.
\end{equation}
Take $(\omega,t) \in A$. Without loss of generality, assume that $(\omega,t)$ is in the set where inequality $\eqref{eq:i}$ is satisfied.\footnote{More precisely,
$$B = \bigg \{(\omega,t)\in \Omega \times \mfT : \langle \nabla_{\nu} \mathcal{H}\big(\nu_t\,,\Tilde{\delta}^\pm_t\,,Q_t^I\,, \alpha_t\,,Y_t^I \big) \cdot (\gamma - \nu_t)\rangle \leq 0 \,,\forall \gamma \in \mathbb{R}_+^2 \bigg\}\,.$$
Then, by definition $\P \otimes \lambda \big(B^c \big) = 0$. We claim that $A \cap B$ is non empty. Indeed, $\P \otimes \lambda \big(A \cap B \big) = \P \otimes \lambda \big(A\big) + \P \otimes \lambda \big(B\big) - \P \otimes \lambda \big(A \cup B \big) \geq \P \otimes \lambda \big(A \big) > 0$. }  
We argue that only one inequality is satisfied. By symmetry, consider that only inequality \eqref{eq:form2} is satisfied. Then, choose $\gamma = (\nu_t^+(\omega),\gamma^-) \in \R_+^2$. 
By (i) we have     
   \begin{align*}
      & \langle \nabla_{\nu} \mathcal{H}\big(\nu_t(\omega)\,,\Tilde{\delta}^\pm_t(\omega)\,,Q_t^I(\omega)\,, \alpha_t(\omega)\,,Y_t^I(\omega) \big)\cdot (\gamma - \nu_t(\omega)) \rangle \\&= \partial_{\nu^-} \mathcal{H} \big(\nu_t(\omega)\,,\Tilde{\delta}^\pm_t(\omega)\,,Q_t^I(\omega)\,, \alpha_t(\omega)\,,Y_t^I(\omega) \big) \, \big(\gamma^- - \nu_t^-(\omega) \big) \leq 0 \,,
    \end{align*}
but we also have 
$$\partial_{\nu^-} \mathcal{H} \big(\nu_t(\omega)\,,\Tilde{\delta}^\pm_t(\omega)\,,Q_t^I(\omega)\,, \alpha_t(\omega)\,,Y_t^I(\omega) \big) \, \big(\gamma^- - \nu_t^-(\omega) \big) > 0 \,,$$  
which is a contradiction.
\end{proof}

Next, we state our main result, which characterizes the informed trader's optimal trading speeds for a given strategy of the market maker.

\begin{theorem}
\label{thm:FBSDE1}
Let $\psi^I\geq 0$ and $\phi^I\geq 0$. The trading speeds of the informed trader  $\process[\nu]\in\mcA$ maximize the performance criterion $J^I$ in  \eqref{eq:perf_crit_markov} if and only if $\process[\nu]\in\mcA$ solve the forward-backward stochastic differential equations
    \begin{equation}
        \begin{cases}
        \label{eq:FBSDE_markov}
             &\nu_t^+ = \frac{1}{2\,\kappa} \, \big(-\Tilde{\delta}_t^+ + Y_t^I\big) \vee 0\,,\\
            &\nu_t^- = \frac{1}{2\,\kappa} \, \big(-\Tilde{\delta}_t^- - Y_t^I \big) \vee 0\,,\\
            & \d Y_t^I = (2\,\phi^I \, Q_t^I - \alpha_t) \, \d t + \d M_t^I\,,\qquad Y_T^I = - 2 \,\psi^I \, Q_T^I\,,\\
            &\d Q_t^I = (\nu_t^+ - \nu_t^-) \, \d t \,, \qquad Q_0^I = 0\,,\\
            &\d Q_t^U = (\nu_t^{U,+} - \nu_t^{U,-})  \, \d t \,,\qquad Q_0^U = 0\,.
        \end{cases}
    \end{equation}
\end{theorem}

\begin{proof}
    We prove the theorem in two parts.
    \\
    \newline
    $\bm\Rightarrow$)
Let $\process[\nu]$
maximize the performance criterion \eqref{eq:perf_crit_markov} and let $\process[\eta]$ be the directions in which we perform the G\^ateaux derivatives below. Choose $\eta_t = \gamma_t - \nu_t$, where $\process[\gamma] \in \mathcal{A}$, take $\varepsilon \in (0,1)$, and write  $\nu^{\varepsilon}_t = \nu_t + \varepsilon \, \eta_t$. Observe that $\process[\nu^\varepsilon] \in \mathcal{A}$. Then it follows that
    $$Q_t^{\nu + \varepsilon \, \eta,I} = Q_t^{\nu,I} + \varepsilon \, Q_t^{\eta,I}\,.$$
Next, to take the G\^ateaux derivative in the direction $\process[\eta]$, denoted by $\langle D_\nu J^I(\nu;\delta) \cdot \eta \rangle$, write
    \begin{align*}
        &J^I(\nu^\varepsilon;\delta,\kappa) = \mathbb{E}\Bigg[\int_0^T \bigg(-(\Tilde{\delta}_t^+ + \kappa \, (\nu^+_t + \varepsilon \, \eta_t^+))\, (\nu^+_t + \varepsilon \, \eta_t^+) - (\Tilde{\delta}_t^- + \kappa \, (\nu^-_t + \varepsilon \, \eta_t^-)) \, (\nu^-_t + \varepsilon \, \eta_t^-) \\
        &\hspace{4cm} + \alpha_t \, (Q_t^{\nu,I} +\varepsilon \, Q_t^{\eta,I})  - \phi^I \, \big((Q_t^{\nu,I})^2 + \varepsilon^2 \, (Q_t^{\eta,I})^2 + 2\, \varepsilon\, Q_t^{\nu,I} \, Q_t^{\eta,I} \big) \bigg) \, \d t \\
       &\hspace{8cm} - \psi^I \left((Q_T^{\nu,I})^2 + \varepsilon^2 \, (Q_T^{\eta,I})^2 + 2\, \varepsilon\, Q_T^{\nu,I} \, Q_T^{\eta,I} \right) \Bigg] \,
    \end{align*}
to obtain 
    \begin{align*}
        \frac{J^I(\nu^\varepsilon;\delta,\kappa) - J^I(\nu;\delta,\kappa)}{\varepsilon} = \mathbb{E}\Bigg[&\int_0^T \bigg(-(\Tilde{\delta}_t^+ +2\, \kappa \, \nu_t^+) \, \eta_t^+ -\kappa \, \varepsilon \, (\eta_t^+)^2 - (\Tilde{\delta}_t^- +2\, \kappa \, \nu_t^-) \, \eta_t^- -\kappa \, \varepsilon \, (\eta_t^-)^2  \\
        &+ \alpha_t \,Q_t^{\eta,I} - \phi^I \,\Big(2 \, Q_t^{\nu,I} \, Q_t^{\eta, I} + \varepsilon \, (Q_t^{\eta,I})^2 \Big) \bigg) \, \d t - \psi^I\, \Big(2 \, Q_T^{I,\nu} \, Q_T^{\eta, I}  + \varepsilon \, (Q_T^{\eta, I})^2 \Big) \Bigg]\,,
    \end{align*}
which implies that 
    \begin{align*}
        &\frac{J^I(\nu^\varepsilon;\delta,\kappa) - J^I(\nu;\delta,\kappa)}{\varepsilon} = \mathbb{E}\Bigg[\int_0^T \bigg(-(\Tilde{\delta}_t^+ +2\, \kappa \, \nu_t^+) \, \eta_t^+  - (\Tilde{\delta}_t^- +2\, \kappa \, \nu_t^-) \, \eta_t^- + \alpha_t\, Q_t^{\eta,I} - 2\,\phi^I \, Q_t^{\nu,I} \, Q_t^{\eta, I}   \bigg) \, \d t\\&\qquad\qquad\qquad\qquad\qquad\,\qquad - 2\,\psi^I\, Q_T^{I,\nu} \, Q_T^{\eta, I} \Bigg] + \varepsilon\, \mathbb{E}\Bigg[ \int_0^T \bigg( -\kappa \,  (\eta_t^+)^2 -\kappa \,  (\eta_t^-)^2 - \phi^I\, (Q_t^{\eta,I})^2 \bigg)\, \d t   - \psi^I \, (Q_T^{\eta,I})^2 \Bigg]\,.   
    \end{align*}
Given that all the processes are in $L^2(\mfT \times \Omega)$, and using the inequality $|a\, b| \leq 2 \, (a^2 + b^2)$, we  take the limit $\varepsilon \rightarrow 0$ to obtain    
    \begin{equation*}
        \langle D_\nu J^I(\nu;\delta,\kappa) \cdot \eta \rangle = \mathbb{E}\Bigg[\int_0^T  \Big(-(\Tilde{\delta}_t^+ +2\, \kappa \, \nu_t^+) \, \eta_t^+ - (\Tilde{\delta}_t^- +2\, \kappa \, \nu_t^-) \, \eta_t^- + \alpha_t\, Q_t^{\eta,I} - 2\, \phi^I \, Q_t^{\nu,I} \, Q_t^{\eta, I}   \Big) \, \d t - 2\, \psi^I \, Q_T^{I,\nu} \, Q_T^{\eta, I} \Bigg]\,.
    \end{equation*}
    Next, use $- 2\, \psi^I \, Q_T^{I,\nu} \, Q_T^{\eta, I} = Y_T^I \, Q_T^{\eta, I}$ and stochastic integration by parts to write 
     \begin{equation*}
        \langle D_\nu J^I(\nu;\delta,\kappa) \cdot \eta \rangle = \mathbb{E}\Bigg[\int_0^T  \Big(-(\Tilde{\delta}_t^+ +2\, \kappa \, \nu_t^+) \, \eta_t^+ - (\Tilde{\delta}_t^- +2\, \kappa \, \nu_t^-) \, \eta_t^- + Y_t^I (\eta_t^+ - \eta_t^-) \Big) \, \d t \Bigg]\,,
    \end{equation*}
    so
    \begin{equation*}
        \langle D_\nu J^I(\nu;\delta,\kappa) \cdot \eta \rangle = \mathbb{E}\Bigg[\int_0^T \langle \nabla_{\nu} \mathcal{H} \big(\nu_t\,,\Tilde{\delta}^\pm_t\,,Q_t^I\,, \alpha_t\,,Y_t^I \big) \cdot \eta_t \rangle \, \d t \Bigg]\,.
    \end{equation*}
    Now, we have that 
    \begin{equation*}
         \langle D_\nu J^I(\nu;\delta,\kappa) \cdot (\gamma-\nu) \rangle = \mathbb{E}\Bigg[\int_0^T \langle \nabla_{\nu} \mathcal{H}\big(\nu_t\,,\Tilde{\delta}^\pm_t\,,Q_t^I\,, \alpha_t\,,Y_t^I \big) \cdot (\gamma_t - \nu_t) \rangle\, \d t \Bigg] \leq 0\,, \qquad \forall \process[\gamma]\in \mathcal{A}\,,
    \end{equation*}
because $\process[\nu]$ maximizes the performance criterion $J^I$.    
Thus, use Lemma \ref{lemma:variational_approach} to write 
    \begin{equation}
    \label{eq:form11}
    \mathbb{P} \otimes \lambda \text{ a.e.}\,,\qquad
        \langle \nabla_{\nu} \mathcal{H}\big(\nu_t\,,\Tilde{\delta}^\pm_t\,,Q_t^I\,, \alpha_t\,,Y_t^I \big) \cdot (\gamma - \nu_t)\rangle \leq 0 \,, \qquad \forall \gamma \in \mathbb{R}_+^2 \,.
    \end{equation}

Next, use Lemma \ref{lemma:equivalence} to show that the speeds $\process[\nu]$ that maximize the performance criterion \eqref{eq:perf_crit_markov} maximize pointwise the Hamiltonian \eqref{eq:hamilt} of the system. \\

Consider the set 
$$A = \bigg\{ (\omega,t) \in \Omega \times \mfT \,:\, \forall \gamma^\pm \in \R_+\quad  \partial_{\nu^\pm} \mathcal{H}\big(\nu_t(\omega)\,,\Tilde{\delta}^\pm_t(\omega)\,,Q_t^I(\omega)\,, \alpha_t(\omega)\,,Y_t^I(\omega) \big) \, \big(\gamma^\pm - \nu_t^\pm(\omega) \big) \leq 0\bigg\}\,,$$
and recall that $\P \otimes \lambda(A^c) = 0$. We carry out the calculations for the trading speed $\nu^+$; those for $\nu^-$ are similar. Take $(\omega,t) \in A$, then,  for all $\gamma^+ \geq 0$, we have
$$\partial_{\nu^+} \mathcal{H}\big(\nu_t(\omega)\,,\Tilde{\delta}^\pm_t(\omega)\,,Q_t^I(\omega)\,, \alpha_t(\omega)\,,Y_t^I(\omega) \big)\, \big(\gamma^+ - \nu_t^+(\omega) \big) \leq 0\,,$$

and, for $\nu_t^+(\omega) >0$, we obtain
$$\partial_{\nu^+} \mathcal{H}\big( \nu_t(\omega)\,,\Tilde{\delta}^\pm_t(\omega)\,,Q_t^I(\omega)\,, \alpha_t(\omega)\,,Y_t^I(\omega)\big) = 0\,.$$
The speed $\nu_t^+(\omega)$ maximizes the Hamiltonian \eqref{eq:hamilt} because  $\nu \rightarrow \mathcal{H}\big( \nu\,,\Tilde{\delta}^\pm_t\,,Q_t^I\,, \alpha_t\,,Y_t^I\big)$ is strictly concave. Moreover if $\nu_t^+(\omega)= 0$, then 
$$\partial_{\nu^+} \mathcal{H}\big( \nu_t(\omega)\,,\Tilde{\delta}^\pm_t(\omega)\,,Q_t^I(\omega)\,, \alpha_t(\omega)\,,Y_t^I(\omega)\big) \leq 0 \,,$$ 
which implies that $\mathcal{H}$ is decreasing on $\mathbb{R}_+$, so the maximum is attained at $\nu^+_t(\omega) = 0$, and $\nu_t^+(\omega)$ is well defined by  \eqref{eq:FBSDE_markov}. The same calculation follows for $\nu_t^-(\omega)$. Finally, $\process[\nu^\pm]$ maximize the Hamiltonian $\P\otimes \lambda$ a.e.. Indeed,  maximizing $\mathcal{H}$ independently in $\nu^+_t$ and $\nu_t^-$ leads to a maximization of $\mathcal{H}$ over $\nu_t$ because we can split $\mathcal{H}$ into a part that depends only on $\nu_t^+$ and one that depends only on $\nu_t^-$.
\\
\newline
$\bm\Leftarrow$)  We prove that if $\process[\nu]$ is given by \eqref{eq:FBSDE_markov}, then it maximizes the performance criterion $ J^I$ in \eqref{eq:perf_crit_markov}. Now, assume that $\process[\nu]$ maximize the Hamiltonian on $\mathbb{R}_+^2$. We prove that $\process[\nu]$ maximize the performance criterion $\nu \rightarrow J^I(\nu)$. Consider $\process[Q^I]$ and $\process[Y^I]$ the associated inventory process and the adjoint process, and define another control $\process[\Tilde{\nu}]$, with its associated inventory process $\process[\Tilde{Q}^I]$. We have 
\begin{align*}
    \mathbb{E}\Bigg[-\psi^I \, (Q_T^I)^2 + \psi^I \,(\Tilde{Q}^I_T)^2  \Bigg] &\geq \mathbb{E}\Bigg[-2 \, \psi^I \, Q_T^I \, (Q_T^I - \Tilde{Q}_T^I) \Bigg]  = \mathbb{E}\Bigg[ Y_T^I \, (Q_T^I - \Tilde{Q}_T^I) \Bigg] \\
    & = \mathbb{E}\Bigg[\int_0^T Y_t^I \, \d (Q_t^I - \Tilde{Q}^I_t) + \int_0^T (Q_t^I - \Tilde{Q}_t^I) \, (2 \, \phi^I \, Q_t^I - \alpha_t) \, \d t \Bigg]\,,
\end{align*}
because  $x \rightarrow - \psi^I \, x^2$ is concave.
Moreover, 
\begin{equation*}
   \mathbb{E}\Bigg[\int_0^T \Big(-(\Tilde{\delta}_t^+ + \kappa \, \nu^+_t)\, \nu_t^+ - (\Tilde{\delta}_t^- + \kappa \, \nu^-_t) \, \nu_t^- + \alpha_t \, Q_t^I  - \phi^I \, (Q_t^I)^2\Big) \, \d t  \Bigg] = \mathbb{E}\Bigg[\int_0^T \mathcal{H}\big( \nu_t\,,\Tilde{\delta}^\pm_t\,,Q_t^I\,, \alpha_t\,,Y_t^I\big) \, \d t - \int_0^T Y_t^I\, \d Q_t^I \Bigg]\,,
\end{equation*}
and we obtain
\begin{align*}
&\mathbb{E}\Bigg[ \int_0^T \bigg(\mathcal{H}\big( \nu_t\,,\Tilde{\delta}^\pm_t\,,Q_t^I\,, \alpha_t\,,Y_t^I\big) -  \mathcal{H}\big( \Tilde{\nu}_t\,,\Tilde{\delta}^\pm_t\,,\Tilde{Q}_t^I\,, \alpha_t\,,Y_t^I\big) \bigg) \, \d t - \psi^I \, (Q_T^I)^2 + \psi^I \, (\Tilde{Q}_T^I)^2- \int_0^T Y_t^I\, \d (Q_t^I - \Tilde{Q}_t^I)\Bigg]\\
    &\qquad \qquad \geq \mathbb{E}\Bigg[\int_0^T  \bigg(\mathcal{H}\big( \nu_t\,,\Tilde{\delta}^\pm_t\,,Q_t^I\,, \alpha_t\,,Y_t^I\big) -  \mathcal{H}\big( \Tilde{\nu}_t\,,\Tilde{\delta}^\pm_t\,,\Tilde{Q}_t^I\,, \alpha_t\,,Y_t^I\big) \bigg) \, \d t +\int_0^T  (Q_t^I - \Tilde{Q}_t^I) \, (2 \, \phi^I\, Q_t^I - \alpha_t) \, \d t \Bigg] \, \\&\qquad \qquad
    \geq \mathbb{E}\Bigg[\int_0^T \bigg(\mathcal{H}\big( \Tilde{\nu}_t\,,\Tilde{\delta}^\pm_t\,,Q_t^I\,, \alpha_t\,,Y_t^I\big) -  \mathcal{H}\big( \Tilde{\nu}_t\,,\Tilde{\delta}^\pm_t\,,\Tilde{Q}_t^I\,, \alpha_t\,,Y_t^I \big)\bigg) \, \d t +\int_0^T  (Q_t^I - \Tilde{Q}_t^I) \, (2 \, \phi^I \, Q_t^I - \alpha_t) \, \d t  \Bigg]\,\\
    &\qquad \qquad= \mathbb{E}\Bigg[\int_0^T \Big(\alpha_t \, (Q_t^I - \Tilde{Q}_t^I) - \phi^I \, (Q_t^I)^2 + \phi^I \, (\Tilde{Q}_t^I)^2 \Big) \, \d t +\int_0^T  (Q_t^I - \Tilde{Q}_t^I) \, (2 \, \phi^I \, Q_t^I - \alpha_t) \, \d t   \Bigg]\,\\
    &\qquad \qquad= \mathbb{E}\Bigg[\int_0^T \phi^I \, (Q_t^I - \Tilde{Q}_t^I)^2 \, \d t \Bigg]\, \geq 0\,.
\end{align*}
Hence,
    $J^I(\nu;\delta,\kappa) \geq J^I(\Tilde{\nu};\delta,\kappa)$,
which concludes the proof.
\end{proof}

The following theorem provides an alternative characterization of the optimal trading strategy. We use this equivalent formulation to obtain the sufficient conditions  for existence and uniqueness of the FBSDE system \eqref{eq:FBSDE_markov}.
\begin{theorem}
\label{thm:hamilt}
    The trading speeds $\process[\nu]$ maximize the performance criterion $J^I$ in \eqref{eq:perf_crit_markov} if and only if
    \begin{equation}
        \begin{cases}
        \label{eq:max_markov}
            &\nu_t^+ = \frac{1}{2\,\kappa} \, \bigg(-\beta^{0}-\beta^{\alpha} \, \alpha_t + \mathbb{E}_t\bigg[\int_t^T (\alpha_s - 2\,\phi^I \, Q_s^I) \, \d s - 2\,\psi^I\, Q_T^I \bigg] -\beta^Q \,Q_t^U \bigg) \vee 0\,,\\
            &\nu_t^- = \frac{1}{2\,\kappa} \, \bigg(-\beta^{0} + \beta^{\alpha}\, \alpha_t - \mathbb{E}_t\bigg[\int_t^T (\alpha_s - 2\,\phi^I \, Q_s^I) \, \d s - 2\,\psi^I\, Q_T^I \bigg] + \beta^Q \,Q_t^U \bigg) \vee 0\,,\\
            & Q_t^I = \int_0^t (\nu_s^+-\nu_s^-)\, \d s\,.
        \end{cases}
    \end{equation}
\end{theorem}

\begin{proof}
    Let $\process[\nu]$ be as defined in \eqref{eq:FBSDE_markov}. Rewrite the BSDE solved by $\process[Y^I]$ as
    \begin{equation*}
        Y_t^I - Y_T^I = \int_t^T (\alpha_s - 2\,\phi^I \, Q_s^I) \, \d s -(M_T^I - M_t^I)\,,
    \end{equation*}
 take its conditional expectation and use the martingale property of $\process[M^I]$ to write
    \begin{equation*}
        Y_t^I = \mathbb{E}_t\Bigg[\int_t^T (\alpha_s - 2\,\phi^I \, Q_s^I) \, \d s - 2\,\psi^I \, Q_T^I \Bigg]\,.
    \end{equation*}
    Then, it follows that $\process[\nu]$ solves \eqref{eq:max_markov}. Now, take the speed $\process[\nu]$ that solves \eqref{eq:max_markov} and write
    \begin{equation}
    \label{eq:martingale_BSDE}
        \mathbb{E}_t\bigg[\int_t^T (\alpha_s - 2\,\phi^I \, Q_s^I) \, \d s - 2\,\psi^I \, Q_T^I \bigg]=
         \mathbb{E}_t\bigg[\int_0^T (\alpha_s - 2\,\phi^I \, Q_s^I) \, \d s - 2\,\psi^I \, Q_T^I \bigg] + \int_0^t ( 2\,\phi^I \, Q_s^I- \alpha_s) \, \d s\,.
         \end{equation}
    Now, define the martingale $\process[M^I]$ by
    \begin{equation*}
        M_t^I =  \mathbb{E}_t\bigg[\int_0^T (\alpha_s - 2\,\phi^I \, Q_s^I) \, \d s - 2\,\psi^I \, Q_T^I \bigg]\,,
    \end{equation*}
    and  write \eqref{eq:martingale_BSDE} as
    \begin{equation*}
        {Y}_t^I = \int_0^t (2\,\phi^I \, Q_s^I - \alpha_s)\,\d s + M_t^I\,,
    \end{equation*}
    so the integral of 
    \begin{equation*}
        \d {Y}_t^I = (2\,\phi^I \, Q_t^I - \alpha_t)\,\d t + \d M_t^I\,
    \end{equation*}
    between $0$ and $T$ is given by 
    \begin{equation*}
        {Y}_T^I = \int_0^T (2\,\phi^I \, Q_s^I - \alpha_s)\,\d s + M_T^I =  \int_0^T (2\,\phi^I \, Q_s^I - \alpha_s)\,\d s  + \int_0^T (\alpha_s - 2\,\phi^I \, Q_s^I) \, \d s - 2\,\psi^I \,Q_T^I = -2\,\psi^I \, Q_T^I\,.
    \end{equation*}
    It follows that $\process[\nu]$ solves \eqref{eq:FBSDE_markov}.
\end{proof}
Finally, we prove a sufficient condition to show the existence and uniqueness of the FBSDE system \eqref{eq:max_markov} over a short time horizon.
\begin{theorem}
    The  system  \eqref{eq:max_markov} admits a unique solution if 
    \begin{equation}
    \label{eq:constant_CT}
        \max \bigg(2\,T^2 \,, 2\,\frac{18 \, T^2 \, (\phi^I)^2 + 16 \, (\psi^I)^2}{\kappa^2} \Bigg) < 1\,.
    \end{equation}
\end{theorem}
\begin{proof}
For $\process[\mathbb{X}] \in \mathbb{S}^{2,1}$, define the associated norm by
\begin{equation}
\lVert \mathbb{X} \rVert_{\mathbb{S}^{2,1}} = \Bigg(\mathbb{E}\bigg[ \sup_{t \in [0,T]} |\mathbb{X}_t|^2 \bigg] \Bigg)^{1/2}\,.
\end{equation}
Next, for a $d$-dimensional process $\process[\mathbb{X}]$, we say that $\process[\mathbb{X}] \in (\mathbb{S}^{2,1})^{\times d} $ when 
\begin{equation*}
    \forall k \in \{1,...d\}\,, (\mathbb{X}_t^{(k)})_{t \in \mfT} \in \mathbb{S}^{2,1}\,,
\end{equation*}
and its associated norm is 
\begin{equation}
    \lVert \mathbb{X} \rVert_{(\mathbb{S}^{2,1})^{\times d}}^2 = \sum_{k=1}^d \, \lVert \mathbb{X}^{(k)}\rVert_{\mathbb{S}^{2,1}}^2\,.
\end{equation}
    The operator 
    \begin{equation*}
            \mathcal{T} : \mathbb{S}^{2,1} \times \mathbb{S}^{2,1} \times \mathbb{S}^{2,1}
            \rightarrow \mathbb{S}^{2,1}\times \mathbb{S}^{2,1} \times \mathbb{S}^{2,1}  \,
    \end{equation*}
     is given by
    \begin{align*}
        \mathcal{T}\big(\nu_t^+\,,\nu^-_t \,, Q_t^I\big) =& \Bigg(\frac{1}{2\,\kappa} \, \bigg(-\beta^{0}-\beta^{\alpha}\, \alpha_t + \mathbb{E}_t\bigg[\int_t^T (\alpha_s - 2\,\phi^I \, Q_s^I) \, \d s - 2\,\psi^I Q_T^I \bigg] -\beta^Q\,Q_t^U \bigg) \vee 0\,,\\&  \frac{1}{2\,\kappa} \, \bigg(-\beta^{0} + \beta^{\alpha} \, \alpha_t - \mathbb{E}_t\bigg[\int_t^T (\alpha_s - 2\,\phi^I \, Q_s^I) \, \d s - 2\,\psi^I Q_T^I \bigg] + \beta^Q\,Q_t^U \bigg) \vee 0\,,\int_0^t (\nu_s^+ - \nu_s^-)\,\d s\Bigg)\,.
    \end{align*}
Consider $\big(\nu^+_t\,,\nu_t^-\,,Q_t^I \big)_{t \in \mfT} \in \mathbb{S}^{2,1} \times \mathbb{S}^{2,1} \times \mathbb{S}^{2,1}$ and $\big(\hat{\nu}^+_t\,,\hat{\nu}_t^-\,,\hat{Q}_t^I \big)_{t \in \mfT}\in \mathbb{S}^{2,1} \times \mathbb{S}^{2,1} \times \mathbb{S}^{2,1}$, then 
\begin{equation}
    \lVert \mathcal{T} \big(\nu^+\,,\nu^- \,, Q^I\big) - \mathcal{T} \big(\hat{\nu}^+\,,\hat{\nu}^-\,,\hat{Q}^I \big) \rVert_{(\mathbb{S}^{2,1})^{\times 3}}^2 \leq \text{(i)} + \text{(ii)} + \text{(iii)}\,,
\end{equation}
where (i), (ii), and (iii) are as follows:
\begin{align*}
    \text{(i)} &= \frac{1}{4\,\kappa^2} \, \Bigg(\mathbb{E} \bigg[\sup_{t \in [0,T]} \bigg| \,\mathbb{E}_t \bigg[\int_t^T 2\, \phi^I (Q_s^I - \hat{Q}_s^I) \, \d s + 2\,\psi^I (Q_T^I - \hat{Q}_T^I) \bigg] \bigg|^2 \, \bigg] \Bigg)\,\\
    &= \frac{1}{4\,\kappa^2}\, \Bigg(\mathbb{E} \bigg[\sup_{t \in [0,T]} \bigg| \,\mathbb{E}_t \bigg[\int_0^T 2\, \phi^I (Q_s^I - \hat{Q}_s^I) \, \d s + 2\,\psi^I (Q_T^I - \hat{Q}_T^I) \bigg]  - \int_0^t 2\, \phi^I (Q_s^I - \hat{Q}_s^I) \, \d s \,\bigg|^2\,\bigg] \Bigg)\,\\
    & \leq \frac{1}{2\,\kappa^2} \, \Bigg(\mathbb{E} \bigg[\sup_{t \in [0,T]} \bigg|\, \mathbb{E}_t \bigg[\int_0^T 2\, \phi^I (Q_s^I - \hat{Q}_s^I) \, \d s + 2\,\psi^I (Q_T^I - \hat{Q}_T^I) \bigg] \bigg|^2 + \sup_{t \in [0,T]} \bigg| \, \int_0^t 2\, \phi^I (Q_s^I - \hat{Q}_s^I) \, \d s \,\bigg|^2\,\bigg] \Bigg)\,\\
    & \leq \frac{1}{2\,\kappa^2} \, \Bigg(4\, \mathbb{E}\bigg[ \bigg(\int_0^T 2\, \phi^I (Q_s^I - \hat{Q}_s^I) \, \d s + 2\,\psi^I (Q_T^I - \hat{Q}_T^I)\bigg)^2 \bigg] +  4\,T \,(\phi^I)^2 \mathbb{E} \bigg[\int_0^T (Q_s^I - \hat{Q}_s^I)^2  \, \d s \bigg] \Bigg)\,\\
    & \leq \frac{1}{2 \, \kappa^2} \, \Bigg(32\, T \, (\phi^I)^2 \,\mathbb{E}\bigg[\int_0^T (Q_s^I - \hat{Q}_s^I)^2 \, \d s + 32 \, (\psi^I)^2 \, (Q_T^I - \hat{Q}_T^I)^2  + 4\,T \,(\phi^I)^2 \int_0^T (Q_s^I - \hat{Q}_s^I)^2  \, \d s\bigg] \Bigg)\,\\
    & \leq \frac{16 \, T^2 \,(\phi^I)^2}{\kappa^2} \, \lVert Q^I - \hat{Q}^I\rVert^2_{\mathbb{S}^{2,1}} + \frac{16  \,(\psi^I)^2}{\kappa^2} \, \lVert Q^I - \hat{Q}^I\rVert^2_{\mathbb{S}^{2,1}} + \frac{2\,T^2 \, (\phi^I)^2}{\kappa^2} \, \lVert Q^I- \hat{Q}^I \rVert^2_{\mathbb{S}^{2,1}} \,\\
    &= \bigg(\frac{18 \, T^2 \,(\phi^I)^2 + 16 \, (\psi^I)^2}{\kappa^2} \bigg) \, \lVert Q^I- \hat{Q}^I \rVert^2_{\mathbb{S}^{2,1}}\,.
\end{align*}
Similarly, 
\begin{align*}
    \text{(ii)} \leq \bigg(\frac{18 \, T^2 \,(\phi^I)^2 + 16 \, (\psi^I)^2}{\kappa^2} \bigg) \, \lVert Q^I- \hat{Q}^I \rVert^2_{\mathbb{S}^{2,1}}\,.
\end{align*}
Lastly, 
\begin{align*}
    \text{(iii)} &= \mathbb{E}\Bigg[\sup_{t \in [0,T]} \bigg(\int_0^t (\nu_s^+ - \hat{\nu}_s^+)\, \d s - \int_0^t(\nu_s^- - \hat{\nu}_s^-) \, \d s \bigg)^2 \Bigg] \\&\leq 2\, \mathbb{E}\Bigg[\sup_{t \in [0,T]} \bigg[\bigg(\int_0^t (\nu_s^+ - \hat{\nu}_s^+)\, \d s \bigg)^2 + \bigg( \int_0^t(\nu_s^- - \hat{\nu}_s^-) \, \d s \bigg)^2 \bigg] \Bigg]\,\\
    &\leq 2\, T \, \mathbb{E}\Bigg[ \int_0^T (\nu_s^+ - \hat{\nu}_s^+)^2\, \d s + \int_0^T(\nu_s^- - \hat{\nu}_s^-)^2 \, \d s \Bigg] \leq 2 \, T^2 \, \bigg( \lVert \nu^+ - \hat{\nu}^+ \rVert^2_{\mathbb{S}^{2,1}} + \lVert \nu^- - \hat{\nu}^- \rVert^2_{\mathbb{S}^{2,1}}\bigg)\,.
\end{align*}
Thus, we obtain 
    \begin{equation}
    \lVert \mathcal{T} \big(\nu^+\,,\nu^- \,, Q^I\big) - \mathcal{T} \big(\hat{\nu}^+\,,\hat{\nu}^-\,,\hat{Q}^I \big) \rVert_{(\mathbb{S}^{2,1})^{\times 3}}^2 \leq C_T\,
    \lVert \big(\nu^+,\nu^-,Q^I\big) - \big(\hat{\nu}^+,\hat{\nu}^-,\hat{Q}^I \big) \rVert^2_{(\mathbb{S}^{2,1})^{\times 3}} \,,
\end{equation}
where $C_T$ is as in \eqref{eq:constant_CT}. Given that $C_T < 1$, we apply Banach's fixed-point theorem to conclude.
\end{proof}
This proof provides existence and uniqueness of the FBSDE system \eqref{eq:FBSDE_markov} over a short-term horizon. The existence and uniqueness over the whole time horizon $[0,T]$ can be proved by the continuity, strict concavity, and coercivity of the performance criterion of the informed trader $J^I$. \\

Now that we characterized the optimal strategy of the informed trader for a given strategy $(\beta^{0},\beta^{\alpha},\beta^Q,\kappa)$ of the market maker, we study the market maker's best response to determine the equilibrium strategies.
\section{Stackelberg equilibrium}\label{sec: equilibrium}
In what follows, the buying and selling trading speeds of the uninformed traders are given by
\begin{align}
 \nu_t^{U+} = \max(0,Z_t)\,\qquad \text{and}\qquad \nu_t^{U-} = -\min(0,Z_t)\,,
\end{align}
where  $\process[Z]$ is an Ornstein--Uhlenbeck process\footnote{See \cite{cartea2025brokers} for previous literature with similar assumptions.} with dynamics
\begin{equation}
\label{eq:UT_TS}
    \d Z_t  = - \eta^Z \, Z_t \, \d t + \sigma^Z_t \, \d W_t^Z\,,
\quad Z_0=0\,.
\end{equation}
 Here, the Brownian motion $\process[W^Z]$ is independent of  $\process[W^\alpha]$ and $\process[W^S]$, and the volatility $\process[\sigma^Z] \in \mathbb{H}^{2,1}$. With these assumptions, the dynamics of the cash $\process[X^U]$ and inventory $\process[Q^U]$ are
\begin{align*}
    &\d X_t^U = -\big(S_t+\delta_t^+ + \kappa \, \nu^{U+}_t\, \big)\,\nu^{U+}_t \,\d t  +\big(S_t-\delta_t^- - \kappa \, \nu^{U-}_t\big)\,\nu^{U-}_t\,\d t\,,\\
    & \d Q_t^U = Z_t \, \d t\,.
\end{align*}
As before, the cash $\process[X^M]$ and inventory $\process[Q^M]$ of the market maker are given by $X_t^M = - X^I_t - X_t^U$ and $Q_t^M = - Q_t^I - Q_t^U$, 
and the market maker's performance criterion is in \eqref{eq: performance criteria}.\\

Uninformed traders are price sensitive. They react to the spread $\big(\delta_t^+ + \delta_t^-\big) = 2\, \beta^0$, to the slope of supply curve $\kappa$, and to the inventory skew control $\beta^Q$ of the market maker. Uninformed flow falls as liquidity becomes more expensive, whether through a wider spread $\beta^0$, a steeper supply curve $\kappa$, or a stronger inventory skew $\beta^Q$.\footnote{
A simple argument to justify this claim is as follows: Consider that the uninformed trading flow is given by equation \eqref{eq:UT_TS}, which define the cash $\process[X^U]$ and inventory $\process[Q^U]$ of the uninformed traders. The PnL is then 
\begin{equation}
    \label{eq:pnl_UT}
    \text{PnL}^\text{UT} = \mathbb{E}\big[X_T^U + Q_T^U \, S_T\big] = \mathbb{E}\Bigg[ -\int_0^T \big( \delta_t^+  +\kappa\, \nu_t^{U+}\big)\, \nu_t^{U+} \, \d t -\int_0^T \big( \delta_t^-  +\kappa\, \nu_t^{U-}\big)\, \nu_t^{U-} \, \d t   \Bigg]\,,
\end{equation}
by independence between the signal $\process[\alpha]$ and the uninformed flow $\process[Z]$. A short calculation shows
\begin{align*}\text{PnL}^\text{UT} = \mathbb{E}\Bigg[ - \int_0^T \beta^0 \, |Z_t| \, \d t - \beta^Q \,  \frac{(Q_T^U)^2}{2}  - \kappa\, \int_0^T \Big((\nu_t^{U+})^2 + (\nu_t^{U-})^2\Big) \, \d t\Bigg]\,,
\end{align*}
where for simplicity we ignored the informed trader. Then, the PnL of the uninformed traders decreases when $\beta^0\,,\kappa\,,\beta^Q$ increase. Consequently, the uninformed traders react to $\beta^0\,,\kappa\,,\beta^Q$, by reducing their trading speed, which reduce their loss.} In our model, the volatility $\sigma^Z_t$, which modulates the trading activity of uninformed traders, depends on the market maker's choices of $\beta^{0}, \beta^Q$, and on the slope of supply curve $\kappa$. Specifically, we model $\sigma^Z_t$ as  
\begin{equation}
\label{eq:vol_param}
\sigma^Z_t = \frac{\hat{\sigma}^Z}{\kappa}\, e^{-(k^0\, \beta^0  + k^Q\,\beta^Q )}\,, \text{ and we use the short-hand notation } \tilde{\sigma}^Z = \hat{\sigma}^Z / \kappa\,.
\end{equation}
Here, $(k^0,k^Q)$ are the price sensitivity parameters to the half-spread and inventory price that characterize the trading activity of the uninformed traders. Mathematically, the functional form of $\sigma^Z$ does not change the problem because we are re-scaling model parameters.\\

\subsection{Order flow of uninformed traders}

The order flow $\mathcal{O}_t$ of the uninformed traders up to time $t$ is given by 
$$\mathcal{O}_t = \int_0^t \big( \nu_s^{U,+} + \nu_s^{U,-}\big) \, \d s\,,$$
and its expectation is 
\begin{equation}
\label{eq:order_flow}
\mathbb{E}[\mathcal{O}_t] = \mathbb{E}\Bigg[\int_0^t |Z_s|\, \d s \Bigg] =\int_0^t\frac{\hat{\sigma}^Z}{\kappa}\, \Bigg(\frac{2}{\pi}\, \int_0^s e^{-2\, (k^0\, \beta^0+ k^Q\,\beta^Q)} \, e^{-2\,\eta^Z\,(s-u)} \, \d u \Bigg)^{1/2}\d s\,.
\end{equation}
As the value of the slope of supply curve $\kappa$ decreases, trading becomes cheaper, so the expected order flow increases. However, in practice, the uninformed flow is not unbounded, so we denote the upper bound of the expected order flow over the interval $[0,T]$ by $\mathfrak{C}_T$.
A short calculation shows that if $\beta^0\geq 0$ and $\beta^Q\geq 0$,\footnote{If $\beta^0 \in \mathbb{R}$ and $\beta^Q \geq 0$, and we assume that there exists $\Bar{\beta} \geq 0$ such that $\beta^0 \geq - \bar{\beta}$, then we have $$\kappa_0 = \frac{\hat{\sigma}^Z}{\mathfrak{C}_T} \, e^{k^0\,\bar{\beta}}\, \int_0^T \sqrt{\frac{1-e^{-2\,\eta^Z\,s} }{\pi\, \eta^Z}}\, \d s\,,$$ and obtain 
$$\sigma_t^Z = \mathfrak{C}_T\, e^{-\big(k^0\,(\beta^0 + \bar{\beta}) + k^Q \,\beta^Q\big) }/ \int_0^T \sqrt{\frac{1-e^{-2\,\eta^Z\,s} }{\pi\, \eta^Z}}\, \d s\,.$$
Next, define $\tilde{\beta}^0 = \beta^0 + \bar{\beta} \geq 0$ and write $$\tilde{\sigma}^Z =  \mathfrak{C}_T / \int_0^T\sqrt{\frac{1-e^{-2\,\eta^Z\,s} }{\pi\, \eta^Z}}\, \d s\,$$ to recover the same parameterization as those in \eqref{eq:kappa_0_opt} and \eqref{eq:tilde_sig_k_0}. The case $\beta^Q < 0$ follows the same argument.} the lowest value of $\kappa$ that the market maker can choose is 
\begin{equation}
\label{eq:kappa_0_opt}
\kappa_0 = \frac{\hat{\sigma}^Z}{\mathfrak{C}_T} \, \int_0^T \sqrt{\frac{1-e^{-2\,\eta^Z\,s}}{\pi\, \eta^Z}}\, \d s\,,
\end{equation}
which is the slope of the supply curve (chosen independently of $\beta$'s) that attracts the maximum expected uninformed order flow over $[0,T]$.\footnote{Indeed, if the market maker could set $\kappa < \kappa_0$, then the maximum uninformed expected order flow could be larger than $\mathfrak{C}_T$, which is impossible by construction.} In this
case, the short-hand notation for the volatility parameter \eqref{eq:vol_param} of the trading speed of the uninformed traders is
\begin{equation}
    \label{eq:tilde_sig_k_0}
    \tilde{\sigma}^Z = \mathfrak{C}_T / \int_0^T\sqrt{\frac{1-e^{-2\,\eta^Z\,s} }{\pi\, \eta^Z}}\, \d s \,.
\end{equation}
The expectation of the uninformed order flow $\mathbb{E}[\mathcal{O}_T\,|\,\beta^0,\beta^Q,\kappa]$ and the variance of the uninformed order flow $\mathbb{V}[\mathcal{O}_T\,|\,\beta^0,\beta^Q,\kappa]$ can be written in closed form.

\begin{proposition}
        \label{eq:exp_order flow}
    Let $\kappa = \kappa_0$ as in \eqref{eq:kappa_0_opt}, then the expected value of the uninformed trading flow is given by 
    \begin{equation}
    \label{eq:expecation uf}
        \mathbb{E}[\mathcal{O}_T\,|\,\beta^0,\beta^Q,\kappa_0] = \mathfrak{C}_T\,e^{-(k^0\,\beta^0  + k^Q \, \beta^Q)}\,.
    \end{equation}
\end{proposition}
\begin{proof}
    Substitute \eqref{eq:tilde_sig_k_0} into equation \eqref{eq:order_flow} so that
    \begin{align*}
        \mathbb{E}\big[\mathcal{O}_T\big]&=  \mathfrak{C}_T \,e^{- (k^0\, \beta^0 + k^Q\,\beta^Q)}\, \Bigg(\int_0^T \sqrt{\frac{1-e^{-2\,\eta^Z\,s}}{\pi\,\eta^Z}}\, \d t \Bigg)^{-1}\,\int_0^T\, \Bigg(\frac{2}{\pi}\, \int_0^t e^{-2\,\eta^Z\,(t-u)} \, \d u \Bigg)^{1/2}\d t\,\\
        &=\mathfrak{C}_T\, e^{- (k^0\, \beta^0 + k^Q\,\beta^Q)}\,\Bigg(\int_0^T \sqrt{\frac{1-e^{-2\,\eta^Z\,s}}{\pi\,\eta^Z}} \, \d t\Bigg)^{-1}\, \int_0^T \sqrt{\frac{1-e^{-2\,\eta^Z\,t}}{\pi\,\eta^Z}}\d t\,,\\&
        = \mathfrak{C}_T\, e^{- (k^0\, \beta^0+ k^Q\,\beta^Q)}\,.
    \end{align*}
\end{proof}
\begin{proposition}
    \label{eq:variance OT}
    Let $\kappa = \kappa_0$ as in \eqref{eq:kappa_0_opt}, the variance $\mathbb{V}[\mathcal{O}_T\, |\,\beta^0,
    \beta^Q,\kappa_0]$ of the uninformed flow is given by   
\begin{align*}
    &\mathbb{V}\big[ \mathcal{O}_T\,|\,\beta^0,
    \beta^Q,\kappa_0\big] =  \mathfrak{C}_T^2\, e^{-2\,(k^0\,\beta^0 +k^Q\,\beta^Q)}\, \times\\&\Bigg({\bigg(\int_0^T \sqrt{1-e^{-2\,\eta^Z\, u}}\, \d u\bigg)^{-2}}\int_0^T \int_0^T\,  \sqrt{(1-e^{-2\,\eta^Z\,t})\,(1-e^{-2\,\eta^Z\,s})}\, \Big(\sqrt{1-\rho_{t,s}^2} + \rho_{t,s}\,\arcsin{\rho_{t,s}}\Big)\, \d t\, \d s\,-1\Bigg)
\end{align*}
with 
$$
    \rho_{t,s} = \frac{e^{-\eta^Z\,|t-s|} - e^{-\eta^Z\,(t+s)}}{\sqrt{(1-e^{-2\,\eta^Z\,t})\,(1-e^{-2\,\eta^Z\,s})}}\,.
$$
\end{proposition}
    See Appendix \ref{sub:var order flow} for a proof.

\subsection{Market maker's performance criterion}
We study the performance criterion of the market maker given the optimal response of the informed trader, and we characterize the leader-follower equilibrium between the informed trader and the market maker.  To simplify the notation, we denote the performance of the market maker by $J^M(\beta^{0},\beta^{\alpha},\beta^Q,\kappa)$ and the performance of the informed trader by $J^{I}(\beta^0,\beta^\alpha,\beta^Q,\kappa)$, where the informed trades optimally for a given displacement strategy $(\beta^{0},\beta^{\alpha},\beta^Q)$ and slope $\kappa$ of the supply curve.  The following theorem presents a quasi-explicit formulation of the performance of the market maker $J^M$ at $\beta^Q = 0$.

\begin{theorem}
\label{thm:comp_stackel}
For $t\in \mfT$, let  $\beta^Q= 0$ and $\phi^{I,M} = \xi^{I,M}=0$. The market maker's performance criterion 
\begin{equation}
\label{eq:big_JM}
    J^M(\beta^0,\beta^\alpha,\kappa) = \mathbb{E} \big[X_T^M + Q_T^M\,S_T \big]\,
\end{equation}
is given by
\begin{align*}
    J^M(\beta^0,\beta^\alpha,&\kappa) = \int_0^T \Bigg[ -\frac{1}{\kappa}\, \int_0^t \mathds{1}_{ \{\mathfrak{F}_s > 0 \}} \, e^{-\eta^\alpha\,(t-s)}\,| \mathfrak{F}_s| \,\mathbb{E}[\alpha_s^2]\, \Phi \Bigg(-\frac{\beta^0}{|\mathfrak{F}_s| \,\sqrt{\mathbb{E}[\alpha_s^2]}}\Bigg)\, \d s \\&\qquad+\frac{1}{\kappa}\, \int_0^t \mathds{1}_{\{\mathfrak{F}_s < 0 \}}\, e^{-\eta^\alpha\,(t-s)}\,| \mathfrak{F}_s| \,\mathbb{E}[\alpha_s^2]\, \Phi \Bigg(-\frac{\beta^0}{|\mathfrak{F}_s| \,\sqrt{\mathbb{E}[\alpha_s^2]}}\Bigg)\, \d s\\&\qquad+\frac{|\mathfrak{F}_t| \,^2}{2\,\kappa} \, \mathbb{E}[\alpha_t^2]\,\Phi \Bigg(\frac{-\beta^0}{|\mathfrak{F}_t| \,\, \sqrt{\mathbb{E}[\alpha_t^2]}} \Bigg) + \frac{\beta^0}{2\,\kappa} \, |\mathfrak{F}_t|  \, \sqrt{\mathbb{E}[\alpha_t^2]} \, \varphi \Bigg(\frac{-\beta^0}{|\mathfrak{F}_t| \, \sqrt{\mathbb{E}[\alpha_t^2]}} \Bigg)  \\&\qquad- \frac{(\beta^0)^2}{2\,\kappa}\, \Phi \Bigg(\frac{-\beta^0}{|\mathfrak{F}_t| \, \sqrt{\mathbb{E}[\alpha_t^2]}} \Bigg) + \kappa \, V(t,\beta^0,\kappa)+ 2 \, \beta^0_t \, \sqrt{\frac{V(t,\beta^0,\kappa)}{2\, \pi}} \\&\qquad+  \beta^\alpha \, \Bigg(\mathds{1}_{\{\mathfrak{F}_t>0\}}\, \frac{\mathbb{E}[\alpha_t^2]}{\kappa}\, |\mathfrak{F}_t|\, \Phi\Bigg(-\frac{\beta^0}{|\mathfrak{F}_t|\,\sqrt{\mathbb{E}[\alpha_t^2]}}\Bigg)- \mathds{1}_{\{\mathfrak{F}_t<0\}}\, \frac{\mathbb{E}[\alpha_t^2]}{\kappa}\, |\mathfrak{F}_t|\, \Phi\Bigg(-\frac{\beta^0}{|\mathfrak{F}_t|\,\sqrt{\mathbb{E}[\alpha_t^2]}} \Bigg)\Bigg)\Bigg]\, \d t\,,
\end{align*}
where 
\begin{align*}
    &F(t) = \frac{1-e^{-\eta^\alpha\,(T-t)}}{\eta^\alpha}\,, \qquad V(t,\beta^0,\kappa) =  (\tilde{\sigma}^Z)^2\, \int_0^t e^{-2\, k^0\, \beta^0} \, e^{-2\,\eta^Z\,(t-s)} \, \d s\,,\\
    &\mathbb{E}[\alpha_t^2] = \frac{(\sigma^\alpha)^2}{2\, \eta^\alpha} \, (1-e^{-2\, \eta^\alpha \, t})\,,\qquad \mathfrak{F}_t = F(t)-\beta^\alpha\,,
\end{align*}
and where $\Phi$ is the cumulative distribution function of the standard Gaussian, and $\varphi$ is the density of the standard Gaussian. 
\end{theorem}

For a proof, see Appendix \ref{appendix:thm_stackel}. Similarly, the performance criterion of the informed trader is
    \begin{align*}
        J^I(\beta^0,\beta^\alpha,&\kappa)= \int_0^T \Bigg[ \frac{1}{\kappa}\, \int_0^t \mathds{1}_{\{\mathfrak{F}_s > 0\}}\,e^{-\eta^\alpha\,(t-s)}\,| \mathfrak{F}_s| \,\mathbb{E}[\alpha_s^2]\, \Phi \Bigg(-\frac{\beta^0}{|\mathfrak{F}_s| \,\sqrt{\mathbb{E}[\alpha_s^2]}} \Bigg)\, \d s \\&\qquad-\frac{1}{\kappa}\, \int_0^t \mathds{1}_{\{\mathfrak{F}_s < 0\}}\,e^{-\eta^\alpha\,(t-s)}\,| \mathfrak{F}_s| \,\mathbb{E}[\alpha_s^2]\, \Phi \Bigg(-\frac{\beta^0}{|\mathfrak{F}_s| \,\sqrt{\mathbb{E}[\alpha_s^2]}} \Bigg)\, \d s\\&\qquad-\frac{|\mathfrak{F}_t| \,^2}{2\,\kappa} \, \mathbb{E}[\alpha_t^2]\,\Phi \Bigg(\frac{-\beta^0}{|\mathfrak{F}_t| \,\, \sqrt{\mathbb{E}[\alpha_t^2]}} \Bigg) - \frac{\beta^0}{ 2\,\kappa} \, |\mathfrak{F}_t|  \, \sqrt{\mathbb{E}[\alpha_t^2]} \, \varphi \Bigg(\frac{-\beta^0}{|\mathfrak{F}_t| \, \sqrt{\mathbb{E}[\alpha_t^2]}} \Bigg)  +\frac{(\beta^0)^2}{2\,\kappa}\, \Phi \Bigg(\frac{-\beta^0}{|\mathfrak{F}_t| \, \sqrt{\mathbb{E}[\alpha_t^2]}} \Bigg)\\&\qquad-  \beta^\alpha \, \Bigg(\mathds{1}_{\{\mathfrak{F}_t>0\}}\, \frac{\mathbb{E}[\alpha_t^2]}{\kappa}\, |\mathfrak{F}_t|\, \Phi\Bigg(-\frac{\beta^0}{|\mathfrak{F}_t|\,\sqrt{\mathbb{E}[\alpha_t^2]}}\Bigg)- \mathds{1}_{\{\mathfrak{F}_t<0\}}\, \frac{\mathbb{E}[\alpha_t^2]}{\kappa}\, |\mathfrak{F}_t|\, \Phi\Bigg(-\frac{\beta^0}{|\mathfrak{F}_t|\,\sqrt{\mathbb{E}[\alpha_t^2]}} \Bigg)\Bigg) \Bigg]\, \d t\,.
    \end{align*}

    \begin{corollary}
We remark that both equations simplify. Indeed, 
\begin{equation}
    \label{eq:IT_perf}
    J^I(\beta^0,\beta^\alpha,\kappa) = \frac{1}{2\,\kappa} \int_0^T \Bigg[ \Big(\mathfrak{F}_t^2\, \mathbb{E}[\alpha_t^2] + (\beta^0)^2\Big) \, \Phi\Bigg(-\frac{\beta^0}{|\mathfrak{F}_t|\,\sqrt{\mathbb{E}[\alpha_t^2]}} \Bigg) \,  - \beta^0\, |\mathfrak{F}_t|  \, \sqrt{\mathbb{E}[\alpha_t^2]} \, \varphi \Bigg(\frac{-\beta^0}{|\mathfrak{F}_t| \, \sqrt{\mathbb{E}[\alpha_t^2]}} \Bigg) \Bigg]\d t\, \,,
\end{equation}
and the performance criterion of the market maker to 
\begin{equation}
    \label{eq:MM_perf}
   J^M(\beta^0,\beta^\alpha,\kappa) = \int_0^T \Bigg(\kappa\, V(t,\beta^0,\kappa) + 2 \, \beta^0 \, \sqrt{\frac{V(t,\beta^0,\kappa)}{2\, \pi}} \,\Bigg)\, \d t - J^I(\beta^0,\beta^\alpha,\kappa)\,. 
\end{equation}
    \end{corollary}

    The following corollary is a direct consequence of Theorem \ref{thm:comp_stackel}.
\begin{corollary}
\label{prop:max_kappa}
    The performance criterion $J^M$ is homogeneous of degree $-1$ with respect to the slope of supply curve $\kappa$. More precisely, for all $\beta^0,\beta^\alpha$, and for all $\kappa \geq \kappa_0$, $J^M(\beta^0,\beta^\alpha, \kappa) = \frac{\kappa_0}{\kappa}\, J^M(\beta^0,\beta^\alpha,\kappa_0)$. Thus, the optimal choice of $\beta^0$ and $\beta^\alpha$ does not depend on the slope $\kappa$ of the supply curve. Finally, if there exist $\beta^0$ and $\beta^\alpha$ such that $J^M(\beta^0,\beta^\alpha,\kappa_0)>0$, then
    \begin{equation}
    \max_{\beta^0,\beta^\alpha,\kappa} J^M(\beta^0,\beta^\alpha,\kappa) = 
    \max_{\beta^0,\beta^\alpha} J^M(\beta^0,\beta^\alpha,\kappa_0)\,.
    \end{equation}
\end{corollary}

\begin{proof}
    Note that $V(t,\beta^0,\kappa)= (\hat{\sigma}^Z)^2\, e^{-2\, k^0\, \beta^0} \, (1-e^{-2\, \eta^Z \, t}) /2\,\eta^Z\,\kappa^2 = V(t,\beta^0,\kappa_0)\,\kappa_0^2 / \kappa^2$. 
\end{proof}

In what follows we define the shadow  price of the signal as the maximum amount the market maker is willing to pay to access the signal. We study as well a partial information setup of the problem, where the informed trader observes a noisy signal, and where the market maker can pay to access a noisy signal. In this situation, we study the information leakage mechanism: how the informed trader extracts the private signal of the market maker through the quotes.

\section{Price of the signal and information leakage}
\label{sec:pricee_of_info}
\subsection{Price of the signal}

Let $p^\alpha$ denote the maximum price the market maker is willing to pay to observe the signal.\footnote{The price $p^\alpha$ is a fixed quantity, hence, the optimal strategy of the informed trader and the optimal response of the market maker are those computed above.} If she observes the signal,  she chooses the optimal value of $\beta^\alpha \geq 0$ to reduce adverse selection costs and sets the quotes 
$$\delta_t^+ = \beta^{0}  - \beta^Q \, Q_t^M +\beta^\alpha\, \alpha_t \,\qquad \text{ and }\qquad \delta_t^- = \beta^{0} + \beta^Q\, Q_t^M  -\beta^\alpha\,\alpha_t\,.$$
On the other hand, if the market maker does not pay to observe the signal, the quote displacements, as discussed above, are given by 
\begin{equation}
\label{eq:fct_form_restrict}
    \delta_t^+ = \beta^{0} - \beta^Q \, Q_t^M\,\qquad \text{ and }\qquad \delta_t^- = \beta^{0}+ \beta^Q\, Q_t^M\,.
\end{equation}
For a given signal skew control $\beta^\alpha$, we denote by $J^M(\beta^\alpha)$ the performance of the market maker when the half-spread control $\beta^0$ and the inventory skew control $\beta^Q$ are chosen optimally, and we define
\begin{equation*}
J^{M,*} = \max_{\beta^\alpha \geq 0} J^M(\beta^\alpha)\,.
\end{equation*}

Let $J^M_0 = J^M(0)$ denote the optimal performance of the market maker when she does not pay for the signal.\footnote{It is equivalent to say that $ J^M_0$ is the Stackelberg equilibrium when the market maker does not observe the signal, so she restricts her set of controls to $\mathcal{A}_0^{MM}$, while $J^{M,*}$ is the Stackelberg equilibrium when the market maker observes the signal, for which the set of controls is $\mathcal{A}_\alpha^{MM}$.} Then, the shadow price $p^\alpha$ is given by 
\begin{equation}
p^\alpha = J^{M,*} -J^M_0\,.
\end{equation}
If $p^\alpha >0$, it is optimal for the market maker to pay for the signal. Indeed, for any price $p^M < p^\alpha$, the market maker's performance after accounting for the fixed costs to acquire the signal is $J^{M,*} - p^M$, which is higher than her performance $J_0^M = J^{M,*}- p^\alpha $ without paying for the signal.\\

Next, we assume both the informed trader and the market maker observe noisy versions of the signal, and study how the informed trader extracts the private signal from the market maker's quotes.

\subsection{Information leakage}
Here, the market maker pays to observe the noisy signal $\process[\alpha^{\varepsilon_M}]$ given by 
\begin{equation}
    \alpha_t^{\varepsilon_M} =\alpha_t + \varepsilon_M\,W_t^{\varepsilon_M}\,,
\end{equation}
where $\process[W^{\varepsilon_M}]$ is a Brownian motion independent of $(W_t^S,W_t^Z,W_t^\alpha)_{t \in \mfT}$, so her quote displacements are given by \begin{equation}
    \delta_t^+ = \beta^{0} + \beta^{\alpha}\,\hat{\alpha}_t^{\varepsilon_M} - \beta^Q\, Q_t^M\,\qquad \text{and} \qquad \delta_t^- = \beta^{0} - \beta^{\alpha}\,\hat{\alpha}_t^{\varepsilon_M} + \beta^Q\, Q_t^M\,,
\end{equation}
where 
\begin{equation}
    \hat{\alpha}_t^{\varepsilon_M} = \mathbb{E}\big[\alpha_t \,|\,\sigma\big((\alpha^{\varepsilon_M}_u)_{u \leq t}\big)\big]\,,
\end{equation}
and with $\beta^\alpha = 0$ when she does not pay to observe the noisy signal. Although the market maker observes $\process[S]$, around which
she quotes, we assume that she estimates the signal from her private noisy signal
only. \\

Similarly, the informed trader observes a noisy signal $\process[\alpha^{\varepsilon_I}]$, given by 
\begin{equation}
    \alpha_t^{\varepsilon_I} = \alpha_t + \varepsilon_I\,W_t^{\varepsilon_I}\,,
\end{equation}
where $\process[W^{\varepsilon_I}]$ is a Brownian motion independent of $(W_t^S,W_t^\alpha,W_t^Z,W_t^{\varepsilon_M})_{t \in \mfT}$. Thus, the informed trader observes the quotes of the market maker, the trading speeds of the uninformed traders, and his own private signal $\alpha^{\varepsilon_I}$. We further assume that he knows the market maker's controls $\beta$. This assumption can be interpreted as the outcome of a statistical learning procedure based on the market maker's observable quotes and inventory; see Appendix \ref{prop:empirical_justif} for a detailed justification .\\

The informed trader's estimate of the signal is  
\begin{equation}
\label{eq:inf_small_filter}\hat{\alpha}_t^{\varepsilon_I} = \mathbb{E}\big[\alpha_t \,|\,\sigma\big((\alpha^{\varepsilon_I}_u)_{u \leq t}\big)\big]\,
\end{equation}
and he uses (i) the controls of the market maker $\beta$, (ii) the trading speeds of the uninformed traders, and (iii) the skew $\process[K]$, which is given by

$$K_t= \frac{1}{2}(S_t^+ + S_t^-) - S_t = \frac{1}{2}(\delta_t^+-\delta_t^-) = \beta^\alpha\,\hat{\alpha}_t^{\varepsilon_M}-\beta^Q Q_t^M$$
 whenever $\beta^\alpha >0$, to observe the  market maker's estimate of the signal $\process[\hat{\alpha}^{\varepsilon_M}]$. Then, the informed trader recovers for all $t \in [0,T]$
\begin{equation}
\label{eq:hat_find}\hat{\alpha}_t^{\varepsilon_M}=\frac{K_t+\beta^Q Q_t^M}{\beta^\alpha}\,.
\end{equation}
Consequently, his filtration  is  $$\mathcal{F}^I_t =\sigma\,\big((Z_u,\alpha_u^{\varepsilon_I},\hat{\alpha}_u^{\varepsilon_M})_{u \leq t}\big)  \quad\text{when}\quad\beta^\alpha > 0\, \quad\text{and}\quad \mathcal{F}^I_t =\sigma\,\big((Z_u,\alpha_u^{\varepsilon_I})_{u \leq t}\big)\quad\text{when}\quad \beta^\alpha = 0\,,\footnote{The informed trader observes $\process[S]$, which he needs to read the skew $\process[K]$ off the quotes, but we assume that he does not use it to estimate the signal: he relies on his private noisy signal $\process[\alpha^{\varepsilon_I}]$, the uninformed flow $\process[Z]$, and the market maker's estimate $\process[\hat\alpha^{\varepsilon_M}]$ revealed by the skew.}$$
and the informed trader's speeds of trading are progressively measurable with respect to this filtration. Next, we characterize the optimal strategy of the informed trader. First, use the tower property to write the performance criterion \eqref{eq: performance criteria} of the informed trader as
\begin{align*}
     J^I(\nu;\delta,\kappa) = \mathbb{E}\Bigg[&\int_0^T -( \beta^{0} + \beta^{\alpha} \, \hat{\alpha}_t^{\varepsilon_M} + \beta^Q \, Q_t^U +\kappa\,\nu_t^+)\,\nu_t^+ \, \d t \\
     &\qquad - \int_0^T ( \beta^{0} - \beta^{\alpha} \, \hat{\alpha}_t^{\varepsilon_M} -\beta^Q \, Q_t^U +\kappa\,\nu_t^-)\,\nu_t^- \, \d t +\int_0^T\hat{\alpha}_t^{I} \, Q_t^I \, \d t - \psi^I \, (Q_T^I)^2 - \phi^I\, \int_0^T (Q_t^I)^2 \, \d t\Bigg]\,,
\end{align*}
where 
\begin{equation}
    \hat{\alpha}_t^{I} = \mathbb{E}\big[\alpha_t \,|\,\mathcal{F}_t^I\big]\,.
\end{equation}
To characterize the optimal trading speed of the informed trader, we need to compute his filter $\process[\hat{\alpha}^I]$ explicitly, for which we need two results. The first result, Theorem \ref{thm:dyn_filters}, states the dynamics of $\process[\hat{\alpha}^{\varepsilon_M}]$, $\process[\hat{\alpha}^{\varepsilon_I}]$, and of 
\begin{equation}
\label{eq:dual_filter}
    \hat{\alpha}_t^{\varepsilon_M,\varepsilon_I} = \mathbb{E}\big[\alpha_t \,|\,\sigma\big((Z_u,\alpha_u^{\varepsilon_M},\alpha_u^{\varepsilon_I})_{u \leq t}\big)\big]\,,
\end{equation}
which is the dual filter, i.e., the filter of the signal when the two private signals are used. \\

The second result, Lemma \ref{lemma:filtr}, shows that the information contained in the market maker's filter $\sigma \big((\hat{\alpha}_t^{\varepsilon_M})_{t \in \mfT}\big)$ is the same as that in the market maker's private signal $\sigma\big(({\alpha}_t^{\varepsilon_M})_{t \in \mfT}\big)$. Consequently, we write the filtration of the informed trader as a function of the private signals and of the uninformed trading speeds.

\begin{theorem}
\label{thm:dyn_filters}
The dynamics of $\process[\hat{\alpha}^{\varepsilon_M}]$, $\process[\hat{\alpha}^{\varepsilon_I}]$, and $\process[\hat{\alpha}^{\varepsilon_M,\varepsilon_I}]$ are given by 
    \begin{equation}
    \label{eq:dyn_filter_eq}
    \begin{cases}
        &\d \hat{\alpha}_t^{\varepsilon_M} = -\eta^\alpha\,\hat{\alpha}^{\varepsilon_M}_t \, \d t + \frac{(\sigma^\alpha)^2 -\eta^\alpha\,P_t^{\varepsilon_M}}{(\sigma^\alpha)^2 + {\varepsilon_M}^2}\, \big( \d \alpha_t^{\varepsilon_M} + \eta^\alpha\,\hat{\alpha}^{\varepsilon_M}_t\,\d t\big)\,,\\
          &\d \hat{\alpha}_t^{\varepsilon_I} = -\eta^\alpha\,\hat{\alpha}^{\varepsilon_I}_t \, \d t + \frac{(\sigma^\alpha)^2 -\eta^\alpha\,P_t^{\varepsilon_I}}{(\sigma^\alpha)^2 + {\varepsilon_I}^2}\, \big( \d \alpha_t^{\varepsilon_I} + \eta^\alpha\,\hat{\alpha}^{\varepsilon_I}_t\,\d t\big)\,,\\
        & \d \hat{\alpha}^{\varepsilon_M,\varepsilon_I}_t = -\eta^\alpha\,\hat{\alpha}^{\varepsilon_M,\varepsilon_I}_t \,\d t + \frac{(\sigma^\alpha)^2-\eta^\alpha\,P_t^{\varepsilon_M,\varepsilon_I}}{(\sigma^\alpha)^2\,\big(\varepsilon_M^2 + \varepsilon_I^2\big) + \varepsilon_M^2\,\varepsilon_I^2}\Big(\,\varepsilon_M^2\,\big( \d \alpha_t^{\varepsilon_I} + \eta^\alpha\,\hat{\alpha}^{\varepsilon_M,\varepsilon_I}_t\,\d t\big) + \varepsilon_I^2\,\big( \d \alpha_t^{\varepsilon_M} + \eta^\alpha\,\hat{\alpha}^{\varepsilon_M,\varepsilon_I}_t\,\d t\big)\Big)\,, \\
        &\frac{\d P_t^{\varepsilon_M}}{\d t} = -2\,\eta^\alpha\,P_t^{\varepsilon_M} + (\sigma^\alpha)^2 - \frac{\big((\sigma^\alpha)^2 - \eta^\alpha\,P_t^{\varepsilon_M}\big)^2}{(\sigma^\alpha)^2 + \varepsilon_M^2}\,,\\
         &\frac{\d P_t^{\varepsilon_I}}{\d t} = -2\,\eta^\alpha\,P_t^{\varepsilon_I} + (\sigma^\alpha)^2 - \frac{\big((\sigma^\alpha)^2 - \eta^\alpha\,P_t^{\varepsilon_I}\big)^2}{(\sigma^\alpha)^2 + \varepsilon_I^2}\,,\\
        &\frac{\d P_t^{\varepsilon_M,\varepsilon_I}}{\d t} = -2\,\eta^\alpha\,P_t^{\varepsilon_M,\varepsilon_I} + (\sigma^\alpha)^2 - \frac{\big((\sigma^\alpha)^2 - \eta^\alpha\,P_t^{\varepsilon_M,\varepsilon_I}\big)^2\,(\varepsilon_M^2 +\varepsilon_I^2)}{(\sigma^\alpha)^2\,\big(\varepsilon_M^2 + \varepsilon_I^2\big) + \varepsilon_M^2\,\varepsilon_I^2}\,,
        \end{cases}
    \end{equation}
    with all the initial conditions equal to zero.
\end{theorem}
\begin{proof}
    This is an application of the Kalman--Bucy filter associated with linear Gaussian observations with correlated signals (see \cite{barucci2026market} for a proof).
\end{proof}
\begin{lemma}
\label{lemma:filtr}
    Let $P^{\varepsilon_M}$ solve the first Riccati equation in the system \eqref{eq:dyn_filter_eq}, then 
\begin{equation}
    \label{eq:max_Pt}
    P_t^{\varepsilon_M} \in [0,P_+^{\varepsilon_M}]\,, \qquad \text{where} \qquad P_+^{\varepsilon_M} = \frac{1}{\eta^\alpha}\,\big(\varepsilon_M\,\sqrt{(\sigma^\alpha)^2 +\varepsilon_M^2}-\varepsilon_M^2\big) < \frac{(\sigma^\alpha)^2}{\eta^\alpha}\,.
\end{equation} 
Consequently, $$\sigma\big((\hat{\alpha}_u^{\varepsilon_M})_{u \leq t}\big) =\sigma\big(({\alpha}_u^{\varepsilon_M})_{u \leq t}\big)\,.$$
\end{lemma}
\begin{proof}
    The ODE 
    $$\frac{\d P_t^{\varepsilon_M}}{\d t} = -2\,\eta^\alpha\,P_t^{\varepsilon_M} + (\sigma^\alpha)^2 - \frac{\big((\sigma^\alpha)^2 - \eta^\alpha\,P_t^{\varepsilon_M}\big)^2}{(\sigma^\alpha)^2 + \varepsilon_M^2} = f(P_t^{\varepsilon_M})\,,$$
    is an autonomous ODE, whose stationarity points are $$P_\pm^{\varepsilon_M} =  \frac{1}{\eta^\alpha}\,\big(\pm{\varepsilon_M}\,\sqrt{(\sigma^\alpha)^2 +{\varepsilon_M}^2}-{\varepsilon_M}^2\big)\,,$$ with $P_-^{\varepsilon_M} < 0 < P_+^{\varepsilon_M}$. Consequently, given that $P_0^{\varepsilon_M} = 0 > P_-^{\varepsilon_M}$, and $f(P_0^{\varepsilon_M}) > 0$, then $P^{\varepsilon_M}$ is an increasing function from $0$ to $P_+^{\varepsilon_M}$, and $P_+^{\varepsilon_M} < (\sigma^\alpha)^2/ \eta^\alpha$. This proves the first part of the lemma. Then, we have $b(t) = \frac{(\sigma^\alpha)^2 -\eta^\alpha\,P_t^{\varepsilon_M}}{(\sigma^\alpha)^2 + \varepsilon_M^2} > 0$  and we reconstruct $\process[\alpha^{\varepsilon_M}]$ from $\process[\hat{\alpha}^{\varepsilon_M}]$. Indeed, we write $$\hat{\alpha}_t^{\varepsilon_M} = \int_0^t \eta^\alpha\,\big(b(s)-1 \big)\,\hat{\alpha}_s^{\varepsilon_M}\,\d s + \underbrace{\int_0^t b(s)\,\d \alpha_s^{\varepsilon_M}}_{X_t}\,,$$
so  $$\int_0^t \frac{1}{b(s)}\,\d X_s = \alpha_t^{\varepsilon_M} = \int_0^t \frac{1}{b(s)}\,\d \hat{\alpha}_s^{\varepsilon_M} - \eta^\alpha\,\int_0^t \hat{\alpha}_s^{\varepsilon_M}\,\frac{\big(b(s)-1\big)}{b(s)}\, \d s\,,$$
because $\alpha_0^{\varepsilon_M} = 0$. Therefore, $\sigma\big(({\alpha}_u^{\varepsilon_M})_{u \leq t}\big) \subset \sigma\big((\hat{\alpha}_u^{\varepsilon_M})_{u \leq t}\big)$, and so $\sigma\big((\hat{\alpha}_u^{\varepsilon_M})_{u \leq t}\big) =\sigma\big(({\alpha}_u^{\varepsilon_M})_{u \leq t}\big)$.
\end{proof}
The same pre-trading learning interpretation applies to the parameters
governing the information processes. Thus, we treat these  parameters and the market maker's controls as known when the equilibrium trading period begins. That is,  they were estimated from observations that were collected prior to the trading window. Appendix \ref{prop:empirical_justif} provides further details on this pre-trading estimation procedure and on the identification of the relevant parameters. \\

Then, by Lemma \ref{lemma:filtr}, the filtration of the informed trader is 
$$\mathcal{F}^I_t =\sigma\,\big((Z_u,\alpha_u^{\varepsilon_I},\alpha^{\varepsilon_M}_u)_{u \leq t}\big)\,\quad\text{when $\beta^\alpha >0$}\,,\quad \text{and } \quad
\mathcal{F}^I_t =\sigma\,\big((Z_u,\alpha_u^{\varepsilon_I})_{u \leq t}\big)\,\quad\text{when}\quad \beta^\alpha = 0\,.$$
 Consequently, by Theorem \ref{thm:dyn_filters}, we have 
\begin{equation}
\label{eq:filter_tot}\hat{\alpha}_t^{I} = \underbrace{\hat{\alpha}_t^{\varepsilon_M,\varepsilon_I}\,\mathds{1}_{\beta^\alpha > 0}}_{\text{leakage}} + \hat{\alpha}^{\varepsilon_I}_t\,\mathds{1}_{\beta^\alpha = 0}\,,
\end{equation}
which represents the leakage of information from the market maker to the informed trader. Indeed, when the market maker pays to observe the signal and chooses $\beta^\alpha > 0$, the filtration of the informed trader is updated, and takes into account the market maker's private signal. Consequently, his filter improves, and so does his optimal strategy. The next proposition shows how the informed trader relies on his own and the market maker's signal as functions of the noise of the signals.
\begin{proposition}
\label{prop:vareps}
    As the private signal of the informed trader becomes infinitely noisy, i.e., $\varepsilon_I \rightarrow \infty$, the dual filter \eqref{eq:dual_filter} reduces to the market maker's filter $\process[\hat{\alpha}^{\varepsilon_M}]$,\footnote{By symmetry, when $\varepsilon_M \rightarrow \infty$, the dual filter \eqref{eq:dual_filter} collapses to the informed trader's private estimate $\process[\hat{\alpha}^{\varepsilon_I}]$.} and so his filter is that of the market maker, i.e., $\hat{\alpha}^I_t = \hat{\alpha}_t^{\varepsilon_M}\,\mathds{1}_{\beta^\alpha > 0}$. That is, the informed trader does not have valuable private information, his only source of information about the signal comes from the quotes of the market maker. \\

    When the level of noise in both signals is the same, i.e., $\varepsilon_I = \varepsilon_M = \varepsilon$, the dual filter \eqref{eq:dual_filter} is the filter of the average of the market maker's and informed trader's private signals, thus
    $$\hat{\alpha}^{\varepsilon_M,\varepsilon_I}_t = \mathbb{E}\big[\alpha_t|\,\sigma\big(((\alpha_u^{\varepsilon_M} + \alpha_u^{\varepsilon_I})/2)_{u \leq t}\big)\big]\,.$$
    Consequently, the informed trader places a larger weight on the observation with the lower noise level. As his own observation noise $\varepsilon_I$ increases, his estimate relies more heavily on the market maker’s private signal. Conversely, as the market maker’s observation noise $\varepsilon_M$ increases, a larger weight is placed on the informed trader’s own private signal.\\

    When the level of noise of the market maker reduces to zero, i.e., $\varepsilon_M \rightarrow 0$, both the dual filter and the filter of the market maker becomes the signal $\alpha$.
\end{proposition}

Finally, the following theorems characterize the optimal trading speeds of the informed trader when the signal is noisy. Theorem \ref{thm:fbsde_filter} characterizes the optimal trading speeds of the informed trader as solution of an FBSDEs system, and Theorem \ref{thm:hamilt_V2} provides an equivalent formulation of the FBSDEs system.
\begin{theorem}
\label{thm:fbsde_filter}
The trading speeds of the informed trader  $\process[\nu]$ maximize the performance criterion $J^I$ if and only if $\process[\nu]$ solve the forward-backward stochastic differential equations
    \begin{equation}
        \begin{cases}
        \label{eq:FBSDE_markov_V2}
             &\nu_t^+ = \frac{1}{2\,\kappa} \, \big(-\Tilde{\delta}_t^+ + Y_t^I\big) \vee 0\,,\\
            &\nu_t^- = \frac{1}{2\,\kappa} \, \big(-\Tilde{\delta}_t^- - Y_t^I \big) \vee 0\,,\\
            & \d Y_t^I = (2\,\phi^I \, Q_t^I - \hat{\alpha}_t^{I}) \, \d t + \d M_t^I\,,\qquad Y_T^I = - 2 \,\psi^I \, Q_T^I\,,\\
            &\d Q_t^I = (\nu_t^+ - \nu_t^-) \, \d t \,, \qquad Q_0^I = 0\,,\\
            &\d Q_t^U = (\nu_t^{U,+} - \nu_t^{U,-})  \, \d t \,,\qquad Q_0^U = 0\,,
        \end{cases}
    \end{equation}
    where $$\Tilde{\delta}_t^\pm = \beta^{0} \pm \beta^{\alpha}\,\hat{\alpha}_t^{\varepsilon_M} \pm \beta^Q\, Q_t^U\,,$$
    and where $\process[M^I]$ is an $\mathcal{F}^I$-martingale.
\end{theorem}
Next, 
\begin{theorem}
\label{thm:hamilt_V2}
    The trading speeds $\process[\nu]$ maximize the performance criterion $J^I$ if and only if
    \begin{equation}
        \begin{cases}
        \label{eq:max_markov_V2}
            &\nu_t^+ = \frac{1}{2\,\kappa} \, \bigg(-\beta^{0}-\beta^{\alpha} \, \hat{\alpha}_t^{\varepsilon_M} + \mathbb{E}_t\bigg[\int_t^T (\hat{\alpha}_s^{I} - 2\,\phi^I \, Q_s^I) \, \d s - 2\,\psi^I\, Q_T^I \bigg] -\beta^Q \,Q_t^U \bigg) \vee 0\,,\\
            &\nu_t^- = \frac{1}{2\,\kappa} \, \bigg(-\beta^{0} + \beta^{\alpha}\, \hat{\alpha}_t^{\varepsilon_M} - \mathbb{E}_t\bigg[\int_t^T (\hat{\alpha}_s^{I} - 2\,\phi^I \, Q_s^I) \, \d s - 2\,\psi^I\, Q_T^I \bigg] + \beta^Q \,Q_t^U \bigg) \vee 0\,,\\
            & Q_t^I = \int_0^t (\nu_s^+-\nu_s^-)\, \d s\,,
        \end{cases}
    \end{equation}
    where the conditional expectation is taken with respect to the filtration $\mathcal{F}^I$.
\end{theorem}
\begin{proof}
    The proofs follow the steps of those for Theorem \ref{thm:FBSDE1} and Theorem \ref{thm:hamilt}.
 \end{proof}
The next section discusses how the market maker's decision to acquire and use the signal depends on the inventory penalties $(\xi^{I,M}, \phi^{I,M})$ of the market maker and of the informed trader, and on information leakage. Subsection \ref{sub:shadow_price_plot} shows that higher inventory penalties $(\xi^{I,M}, \phi^{I,M})$ reduce the shadow price $p^\alpha$ of the signal, and that the half-spread control $\beta^0$ and the inventory skew control $\beta^Q$ may play similar roles. Subsection \ref{sub:info_leakage} shows that when the noise $\varepsilon_I$ in the private signal of the informed trader is higher, the market maker's willingness to pay for her own signal decreases because the informed trader relies more on the information that her quotes reveal. Finally, Subsection \ref{sub:leak_mm} shows that when the market maker does not observe the signal, a higher volatility $\sigma^\alpha$ of the signal leads to wider spreads (higher $\beta^0$) and reduces her performance.

 \section{Numerical Results}\label{sec: resutls}
In Theorem \ref{thm:FBSDE1}, the trading speeds of the informed trader solve a nonlinear FBSDEs system. Next, we use neural networks to solve this system.  In particular, we use \eqref{eq:FBSDE_markov} to simulate the FBSDE system and use the martingale representation theorem to simulate the process $\process[Y^I]$ given by
\begin{equation}
\label{eq:BSDE_nn}
    \d Y_t^I = (2\,\phi^I \, Q_t^I -\alpha_t)\, \d t + \mathcal{Z}^S_t \, \d W_t^S + \mathcal{Z}_t^\alpha \, \d W_t^\alpha + \mathcal{Z}_t^Z \, \d W_t^Z\,, \qquad Y_T^I = - 2 \, \psi^I \, Q_T^I \,,
\end{equation}
where the processes $\process[\mathcal{Z}^{S,\alpha,Z}]$ are square integrable and progressively measurable, and we estimate them with neural networks. Formally, we simulate the process
\begin{equation}
    \d Y_t^\theta = (2\,\phi^I \, Q_t^I -\alpha_t)\, \d t + \mathcal{Z}^{S,\theta}_t \, \d W_t^S + \mathcal{Z}_t^{\alpha,\theta} \, \d W_t^\alpha + \mathcal{Z}_t^{Z,\theta} \, \d W_t^Z\,, \qquad Y_0^\theta = Y^\theta\,,
\end{equation}
where $\mathcal{Z}^{x,\theta}_t= \mathcal{Z}^x(\theta,t, Q_t^I, Q^U_t, \alpha_t,Z_t, \beta^0, \beta^\alpha, \beta^Q)$, $Y^\theta  = Y(\theta, \beta^0, \beta^\alpha, \beta^Q)$ and $\theta$ denotes the collection of trainable neural-network parameters. Next, we simulate the FBSDE system in \eqref{eq:FBSDE_markov}, see \cite{andersson2025deep,ji2020three}. We construct $\process[Y^\theta]$ and $\process[Q^I]$ forward in time and minimize the loss function
\begin{equation}
   \mathcal{L}(\theta) = \mathbb{E}\Big[  \big\lvert Y_T^\theta + 2\, \psi^I \, Q_T^I \big\rvert^2 \Big]\,.
\end{equation}
During training, the expectation is approximated by Monte Carlo simulation, while the market maker's controls $(\beta^0,\beta^\alpha,\beta^Q)$ are sampled over their admissible parameter domain. This allows a single collection of networks to approximate the solution of the FBSDE over a range of quoting policies. \\

\begin{figure}[H]
    \centering
    \includegraphics[width=.7\textwidth]{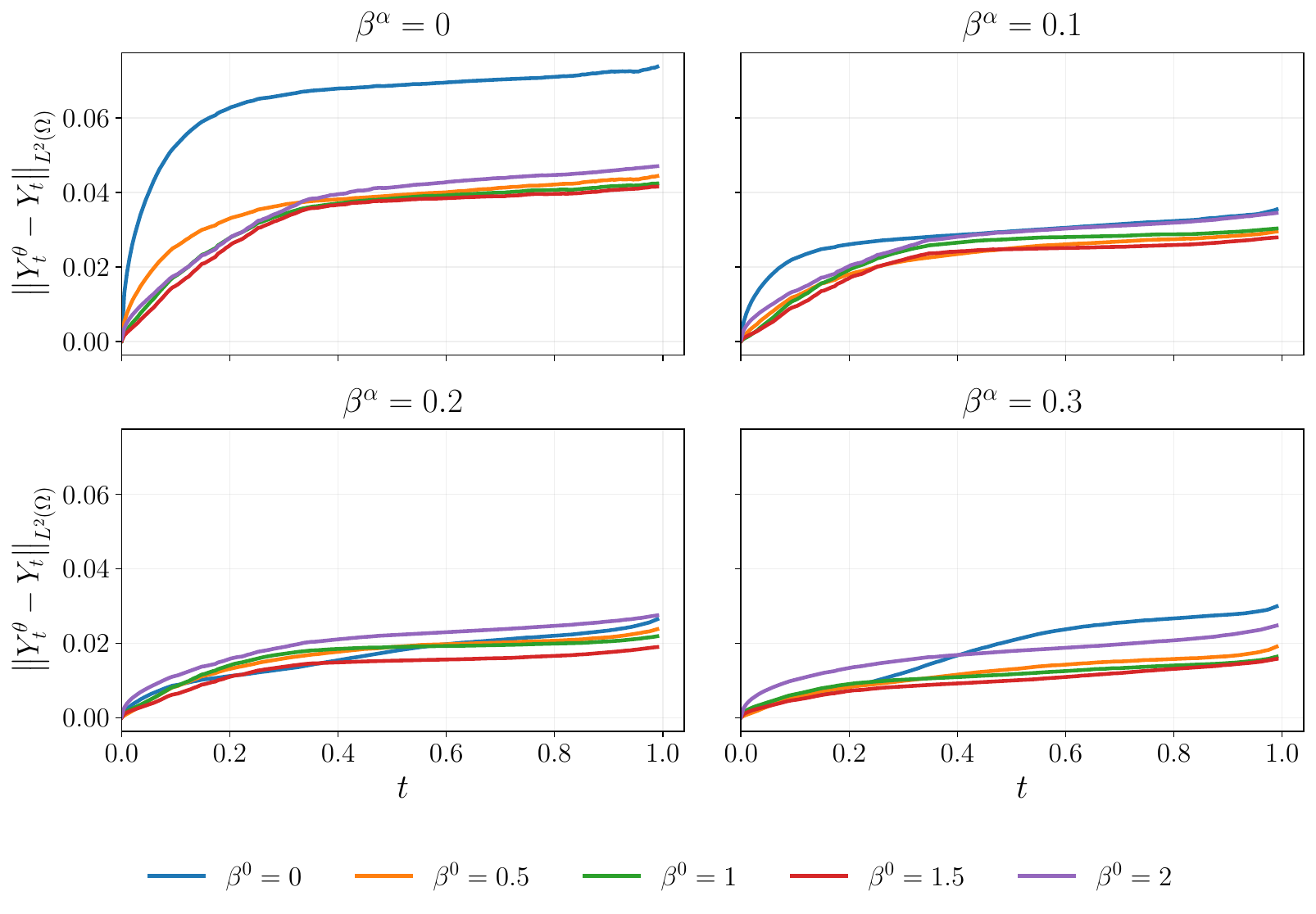}
    \caption{Mean square error of the solution of the BSDE $\process[Y^\theta]$ and its associated closed form $\process[Y]$ when the informed trader's inventory penalties $(\phi^I,\xi^I)$ and the inventory skew control $\beta^Q$ are set to zero.}
    \label{fig:NN_error}
\end{figure}

We know that when the informed trader's inventory penalties $(\phi^I,\xi^I)$ and the inventory skew control $\beta^Q$ are set to zero,\footnote{This leads to $\psi^I = \xi^I + \beta^Q / 2 = 0.$} the BSDE $\process[Y^\theta]$ admits a closed form solution given by 

$$Y_t = \mathbb{E}\bigg[\int_t^T \alpha_s \d s\bigg] = \alpha_t \, \frac{1-e^{-\eta^\alpha \, (T-t)}}{\eta^\alpha}\,.$$
Figure \ref{fig:NN_error} shows the mean square error of the neural network approximation against this closed-form solution; more precisely, we show $\lVert Y_t^\theta - Y_t \rVert_{L^2(\Omega)}=\sqrt{\mathbb{E}\big[(Y_t^\theta - Y_t)^2\big]}$ as a function of $t$, $\beta^0$, and $\beta^\alpha$, when the informed trader's inventory penalties $(\phi^I,\xi^I)$ and the inventory skew control $\beta^Q$ are set to zero. The errors are small across in the range of parameters we consider, which shows the neural-network approximation accurately reproduces the analytical solution when we have one.

    In the benchmark simulations below, we use  $T=1$, $\sigma^S =1$, $\sigma^\alpha = 5$, $\eta^\alpha = 0.3$, $\eta^Z = 10$, $k^0 = 0.6$, $k^Q = 0.4$, $\phi^{I,M} = 0.1$, $\xi^{I,M} = 0.1$, $\mathfrak{C}_T = 8.5$ and $\hat{\sigma}^Z = 3.5$.\footnote{From the values of $\mathfrak{C}_T$, $\eta^Z$, and $\hat{\sigma}^Z$ we obtain $\kappa_0=0.07$ and $\tilde{\sigma}^Z=50$.} The values of the market maker's controls $(\beta^0,\beta^\alpha,\beta^Q)$ are independent of time, and we simulate the equilibrium strategies. We restrict ourselves to non-negative controls $(\beta^0\,,\beta^\alpha\,,\beta^Q\,,\kappa)$ due to the structure of the uninformed traders trading flow \eqref{eq:order_flow}. \\

By Corollary \ref{prop:max_kappa}, the slope of the supply curve $\kappa$ that maximizes the performance criterion $J^M$ of the market maker is given by $\kappa_0$. For simplicity, even when $\beta^Q \neq 0$, we fix $\kappa = \kappa_0$ so that the slope of the supply curve $\kappa$ is the one that attracts the most uninformed expected flow.

\subsection{Shadow price of acquiring the signal}
\label{sub:shadow_price_plot}

\begin{figure}[H]
    \centering
    \includegraphics[width=\textwidth,height=0.75\textheight,keepaspectratio]{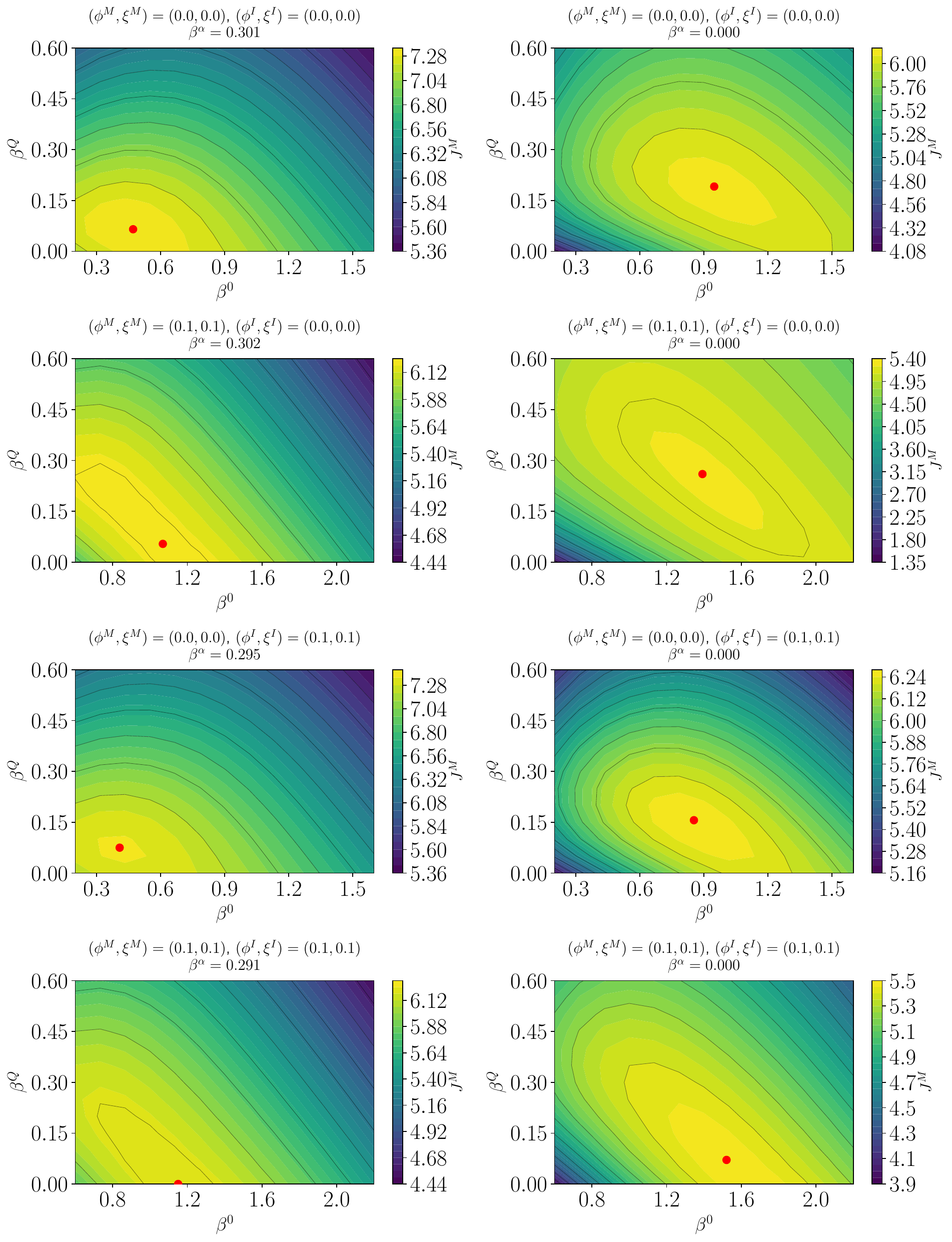}
    \caption{Performance of the market maker $J^M$ as a function of the half-spread $\beta^0$ and the inventory skew $\beta^Q$, with the signal skew at its optimal value (left) and without the signal (right) for the configurations of Table \ref{table_shadow_price_phi}. The red dots represent the optimal controls of Table \ref{table_shadow_price_phi}.}
    \label{fig:shadow_prices_all}
\end{figure}

Table \ref{table_shadow_price_phi} reports the shadow price $p^\alpha$ of the signal together with the market maker's optimal controls with and without the signal, for different values of the inventory penalties $\phi^{I,M}$ and $\xi^{I,M}$. Figure \ref{fig:shadow_prices_all} shows, for each configuration, the market maker's performance $J^M$ as a function of the half-spread $\beta^0$ and the inventory skew $\beta^Q$, with the signal skew fixed at its optimal value (left panels) or fixed at zero (right panels).\\

First, higher inventory penalties for the informed trader decrease the shadow price of the signal. When holding inventory becomes more costly for the informed trader, he trades less aggressively on his information. This reduces the adverse selection faced by the market maker and, consequently, the value of observing the signal.\\

Second, higher inventory penalties for the market maker also decrease the shadow price of the signal. The signal allows the market maker to limit adverse selection while quoting tighter spreads to attract uninformed flow. When inventory is costly, this additional uninformed flow is less valuable. Uninformed flow is persistent and, because uninformed traders do not change the direction of their trades in response to the quotes, it generates inventory that the market maker may struggle to offload. She therefore quotes wider spreads both with and without the signal, and the signal adds less to her performance. On the other hand, the signal skew $\beta^\alpha$ is essentially unaffected by inventory penalties. Indeed, it prices the informed trader's valuation of the signal, which is determined by the dynamics of the signal, while inventory risk is managed through the half-spread and the inventory skew.\\

Third, the inventory skew $\beta^Q$ is used mainly when the market maker does not observe the signal (right panels).  The inventory skew makes the informed trader's own trades move the quotes against him, which limits how aggressively he trades on his information. Thus, one can see the inventory skew as an imperfect substitute for the signal. When the market maker observes the signal, the optimal inventory skew is small in all configurations and, when the market maker faces inventory penalties, quoting policies with $\beta^Q=0$ perform as well as the optimum (left panels of Figure \ref{fig:shadow_prices_all}). \\

Figure \ref{fig:shadow_prices_all} also shows how the optimal controls are determined. Without inventory penalties for the market maker (first and third rows), the optimum is concentrated on a small value of the parameters space. In contrast to the case where the market maker does not have inventory penalties (first and third row), with inventory penalties (second and fourth rows) the half-spread and the inventory skew become substitutes of one another; a wider spread with a smaller inventory skew performs almost as well as a narrower spread with a larger inventory skew. Both controls then do the same job: they reduce the uninformed flow, and hence the inventory it creates, and they make it more costly for the informed trader to exploit his information. The values of $\beta^0$ and $\beta^Q$ in Table \ref{table_shadow_price_phi} are then one of many nearly optimal choices, while the shadow price and the signal skew are unaffected.\\

\begin{table}[H]
\centering
\begin{tabular}{c|c|ccc|cc|c}
\hline
\hline
\noalign{\vskip-1mm}
\noalign{\vskip 2mm}
 & & \multicolumn{3}{c|}{With signal} & \multicolumn{2}{c|}{Without signal} & \\
\cline{3-7}
\noalign{\vskip-1mm}
\noalign{\vskip 2mm}
$(\phi^M, \xi^M)$ & $(\phi^I, \xi^I)$ & $\beta^0$ & $\beta^\alpha$ & $\beta^Q$ & $\beta^0$ & $\beta^Q$ & $p^\alpha$\\
\noalign{\vskip-1mm}
\noalign{\vskip 2mm}
\hline
\hline
\noalign{\vskip-1mm}
\noalign{\vskip 2mm}
$(0.0,0.0)$ & $(0.0,0.0)$ & $0.471$ & $0.301$ & $0.065$ & $0.948$ & $0.191$ & $1.236$ \\
$(0.1,0.1)$ & $(0.0,0.0)$ & $1.069$ & $0.302$ & $0.054$ & $1.392$ & $0.260$ & $0.963$ \\
\hline
\hline
$(0.0,0.0)$ & $(0.1,0.1)$ & $0.408$ & $0.295$ & $0.075$ & $0.853$ & $0.156$ & $1.125$ \\
$(0.1,0.1)$ & $(0.1,0.1)$ & $1.151$ & $0.291$ & $0.000$ & $1.521$ & $0.071$ & $0.791$ \\
\hline
\hline
\end{tabular}
\caption{Shadow price of the signal and optimal controls of the market maker with the signal and without it ($\beta^\alpha=0$), for different inventory penalties $(\phi^{I,M}, \xi^{I,M})$. When the market maker faces inventory penalties, the half-spread and the inventory skew are not separately well determined: other combinations along a ridge perform almost equally well (see Figure \ref{fig:shadow_prices_all}).}
\label{table_shadow_price_phi}
\end{table}

\begin{figure}[H]
    \centering
    \includegraphics[width=.4\textwidth]{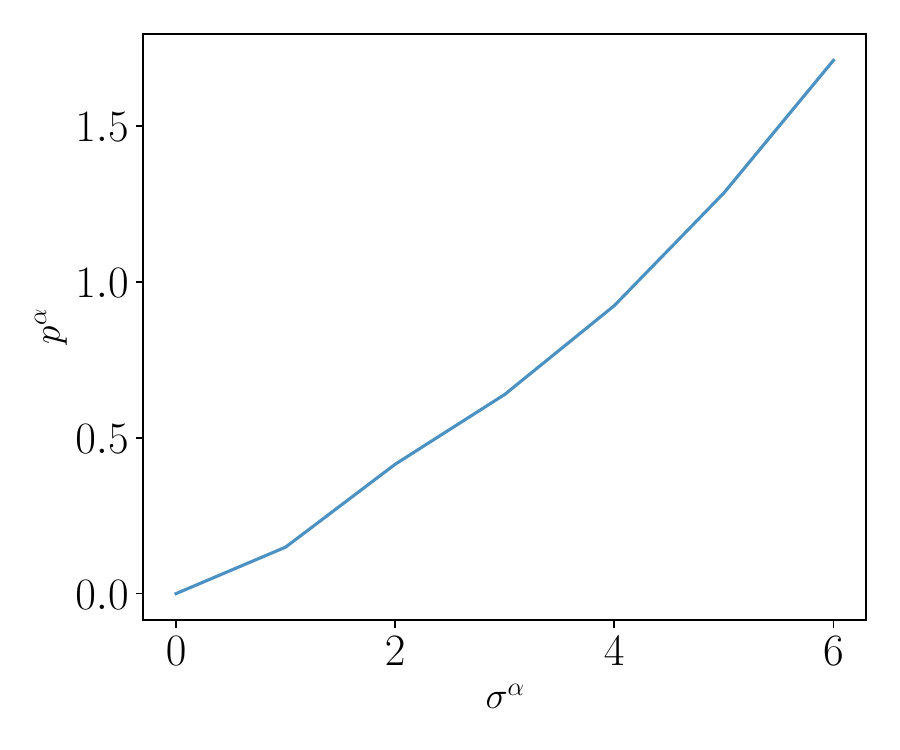}
    \caption{The shadow price $p^\alpha$ as a function of the volatility parameter $\sigma^\alpha$ of the signal. The inventory skew control parameter $\beta^Q$ is set to zero, and the inventory penalty for the market maker and that for the informed trader are set to zero, i.e., $\phi^{I,M} = \xi^{I,M} = 0$.}
    \label{fig:shadow_prices}
\end{figure}

In what follows, we set $\phi^{I,M} = \xi^{I,M} = \beta^Q=0$, which yields the closed-form solution of Theorem \ref{thm:comp_stackel} and isolates the role of the signal in the market maker's quotes. Figure \ref{fig:shadow_prices} shows the shadow price $p^\alpha$ as a function of the volatility $\sigma^\alpha$  parameter of the signal.  As the value of $\sigma^ \alpha$ increases, the price of the asset is more responsive to the signal (because the signal spends more time away from zero and reaches larger values with higher probabilities). Consequently, larger values of $\sigma^\alpha$ leads to larger values of the shadow price $p^\alpha$. Intuitively, knowing the signal is more valuable for the market maker when the signal-to-noise ratio increases and so knowing the signal enables the market maker to provide liquidity with better informed quotes.

\subsection{Information leakage from the market maker to the informed trader}
\label{sub:info_leakage}
The market maker faces a trade-off between acquiring information to manage adverse selection risk and revealing part of this information through the quotes she posts. Indeed, with a more informative signal the market maker can skew quotes more efficiently to reduce adverse selection costs. However, these quote adjustments reveal information to the informed trader, who uses the extra information coming from the market maker's quoting policy to improve his own trading strategy. Consequently, the value of information depends not only on the quality of the signal itself, but also on the extent to which this information is leaked through the market maker’s quotes. \\

 In the following, we study the impact of the noise levels $(\varepsilon_I,\varepsilon_M)$ on the optimal controls of the market maker, and on the shadow price of the signal. We restrict the simulations to the case where $\beta^Q = \xi^{I,M} = \phi^{I,M} = 0$, so the system in \eqref{eq:max_markov_V2} reduces to

    \begin{equation}
        \begin{cases}
            &\nu_t^+ = \frac{1}{2\,\kappa_0} \, \bigg(-\beta^{0}-\beta^{\alpha} \, \hat{\alpha}_t^{\varepsilon_M} + \big(\hat{\alpha}_t^{\varepsilon_M,\varepsilon_I}\,\mathds{1}_{\beta^\alpha > 0} + \hat{\alpha}^{\varepsilon_I}_t\,\mathds{1}_{\beta^\alpha = 0}\big) \, \frac{1-e^{-\eta^\alpha\,(T-t)}}{\eta^\alpha} \bigg) \vee 0\,,\\
            &\nu_t^- = \frac{1}{2\,\kappa_0} \, \bigg(-\beta^{0} + \beta^{\alpha}\, \hat{\alpha}_t^{\varepsilon_M} - \big(\hat{\alpha}_t^{\varepsilon_M,\varepsilon_I}\,\mathds{1}_{\beta^\alpha > 0} + \hat{\alpha}^{\varepsilon_I}_t\,\mathds{1}_{\beta^\alpha = 0}\big) \, \frac{1-e^{-\eta^\alpha\,(T-t)}}{\eta^\alpha} \bigg) \vee 0\,,\\
            & Q_t^I = \int_0^t (\nu_s^+-\nu_s^-)\, \d s\,,
        \end{cases}
    \end{equation}
and we denote the associated shadow price by $p^{\alpha,\varepsilon}$. We study how the shadow price $p^{\alpha,\varepsilon}$ and the optimal controls of the market maker change as the level of noise $\varepsilon = (\varepsilon_I,\varepsilon_M)$ in the signal change. In Appendix \ref{appendix:leakage}, we study the information leakage phenomenon in the case where (i) the half spread $\beta^0$ is zero, (ii) the inventory skew control $\beta^Q$ is considered, (iii) the inventory penalties $(\xi^{I,M},\phi^{I,M})$ are non negative, and when (iv) the informed trader does not have a private information, i.e., $\varepsilon_I \rightarrow \infty$.

    \begin{table}[H]
\centering
\begin{tabular}{c|c|c}
\hline
\hline
\noalign{\vskip-1mm}
\noalign{\vskip 2mm}
Noise $(\varepsilon_I,\varepsilon_M)$ &shadow price $p^{\alpha,\varepsilon}$ & optimal $(\beta^0,\beta^\alpha)$\\
\noalign{\vskip-1mm}
\noalign{\vskip 2mm}
\hline
\hline
\noalign{\vskip-1mm}
\noalign{\vskip 2mm}
$(0.50,0.50)$ &$1.410$ & $(0.520,  0.313)$\\
$(0.50,1.00)$ &$1.379$ & $(0.546,  0.313)$\\
$(0.50,3.00)$ &$1.077$ & $(0.786,  0.340)$\\
$(0.50,5.00)$ &$0.752$ & $(0.986,  0.380)$\\

\hline
\hline
$(1.00,0.50)$ &$1.361$ & $(0.520,  0.313)$\\
$(1.00,1.00)$ &$1.347$ & $(0.533,  0.313)$\\
$(1.00,3.00)$ &$1.076$ & $(0.760,  0.340)$\\
$(1.00,5.00)$ &$0.754$ & $(0.960,  0.373)$\\

\hline
\hline
$(3.00,0.50)$ &$0.918$ & $(0.520,  0.313)$\\
$(3.00,1.00)$ &$0.930$ & $(0.506,  0.313)$\\
$(3.00,3.00)$ &$0.878$ & $(0.573,  0.333)$\\
$(3.00,5.00)$ &$0.670$ & $(0.733,  0.360)$\\
\hline
\hline
$(+\infty,0.00)$ &$0.000$ & $(0.000,  0.000)$\\
\hline
\hline
\end{tabular}
  \caption{Shadow price $p^{\alpha,\varepsilon}$ of acquiring the noisy signal, where the inventory skew control $\beta^Q$ and the inventory penalties $\xi^{I,M}$ and $\phi^{I,M}$ are zero.}
  \label{table_shadow_corrupted_V2}
\end{table}

Table \ref{table_shadow_corrupted_V2} reports the shadow price of acquiring the noisy signal as a function of the noise levels $(\varepsilon_I,\varepsilon_M)$. For a fixed noise $\varepsilon_I$ in the private signal of the informed trader, a higher noise $\varepsilon_M$ in the private signal of the market maker generally decreases the shadow price $p^{\alpha,\varepsilon}$ and increases both the half-spread control $\beta^0$ and the signal skew control $\beta^\alpha$. Economically, a noisier signal reduces the ability of the market maker to extract reliable directional information. Her estimate $\hat{\alpha}^{\varepsilon_M}$ varies less, so her quotes move less with the signal although the signal skew control is higher, and she relies more on the half-spread to mitigate adverse selection costs. We see this effect in the decrease of the shadow price $p^{\alpha,\varepsilon}$ when $\varepsilon_M$ is high. The exception is $\varepsilon_I=3$, where the shadow price increases when $\varepsilon_M$ increases from $0.5$ to $1$ because a noisier signal also leaks less information to the informed trader. \\

Also, increasing the value of the informed trader's private signal noise $\varepsilon_I$ also reduces the shadow price of the signal. When the informed trader observes a noisier signal, his estimate $\hat{\alpha}^I$ becomes less informative, which weakens the market maker's exposure to adverse selection. Consequently, the market maker has less incentive to exploit informational asymmetries through quote skewing, leading to a reduction in the optimal signal skew $\beta^\alpha$. \\

In the limit where the private signal of the informed trader is infinitely noisy, i.e., $\varepsilon_I = +\infty$ and where the private signal of the market maker is perfect, i.e., $\varepsilon_M = 0$, the shadow price drops to zero. In this case, where the only source of information of the informed trader about the signal comes from the quotes of the market maker, the market maker is better off not skewing her quotes with respect to the signal to avoid the informed trader accessing the private information. Given that the market maker does not face adverse selection, she reduces the spread to attract as much as uninformed flow as possible. \\

More generally, these results show that the value of information depends on the statistical quality of the signal and on how much the informed trader improves his estimate by observing the market maker's quotes. In particular, a more informative signal may be less valuable to the market maker when the signal skew allows the informed trader to infer too much information from her quotes. Thus, the market maker faces a trade-off between using the signal to mitigate adverse selection costs and limiting the information she leaks through her quoting policy.\\
 
\subsection{The market maker without the signal}
\label{sub:leak_mm}
\begin{figure}[H]
    \centering
    \includegraphics[width=.8\textwidth]{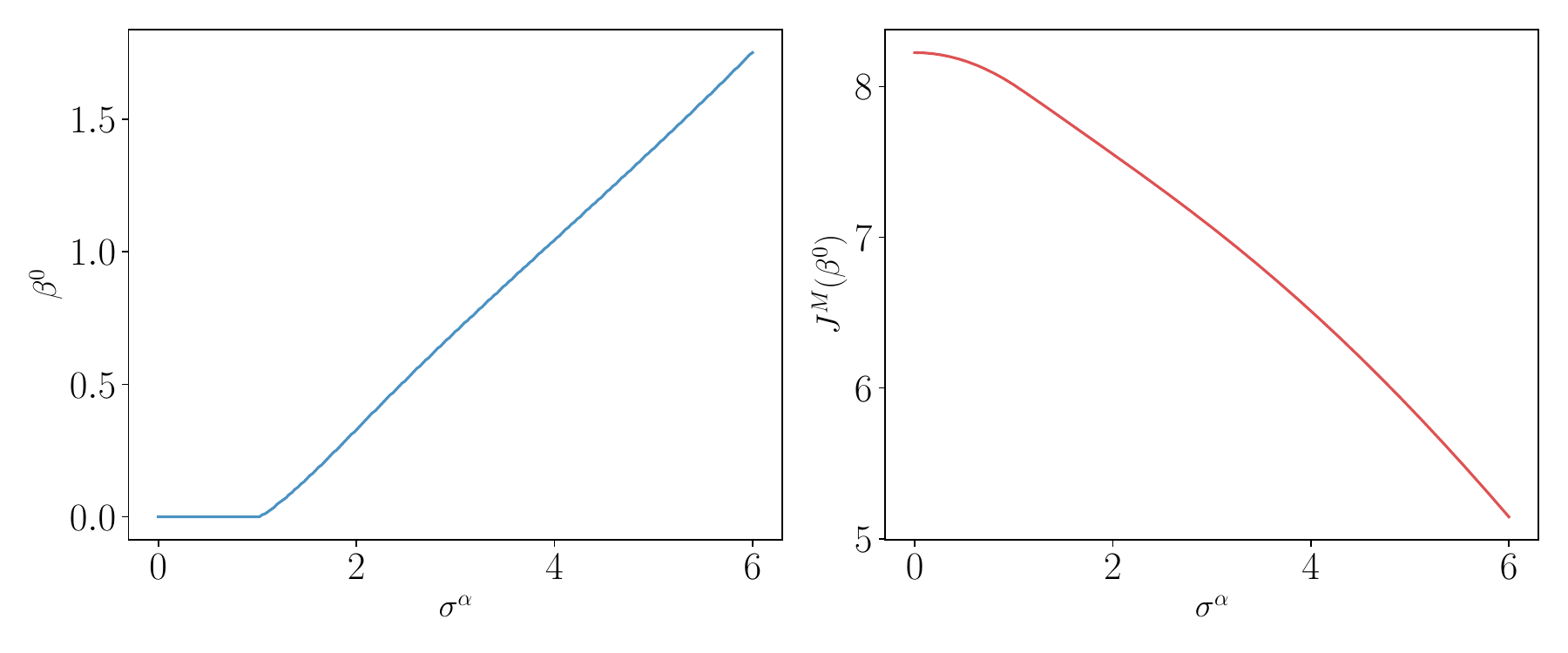}
    \caption{Optimal half-spread $\beta^0$ (left) and optimal performance $J^M$ of the market maker (right) as functions of the volatility $\sigma^\alpha$ of the signal when she does not observe the signal. The inventory skew control $\beta^Q$, the signal skew control $\beta^\alpha$, and the inventory penalties $\phi^{I,M}$ and $\xi^{I,M}$ are zero.}
    \label{fig:stackel_sig_alpha}
\end{figure}

Finally, we study how the volatility $\sigma^\alpha$ of the signal affects the quotes and the performance of the market maker when she does not observe the signal. We set $\beta^\alpha=\beta^Q=0$ and $\phi^{I,M}=\xi^{I,M}=0$, so Theorem \ref{thm:comp_stackel} applies and her displacements are $\delta^\pm_t=\beta^0$. These displacements are constant, so they do not respond to the signal or to the order flow. However, the optimal half-spread depends on the law of the signal because the market maker anticipates the optimal response of the informed trader in \eqref{eq:max_markov} when she chooses $\beta^0$. Figure \ref{fig:stackel_sig_alpha} shows the optimal half-spread control $\beta^0$ and the optimal performance $J^M$ of the market maker as functions of $\sigma^\alpha$. By \eqref{eq:MM_perf}, the adverse selection costs of the market maker are the performance $J^I$ of the informed trader in \eqref{eq:IT_perf}. For a given half-spread, these costs increase with $\sigma^\alpha$ because the signal becomes more informative about future price movements and the informed trader trades larger volumes. The optimal half-spread is zero for low values of $\sigma^\alpha$ and increases with $\sigma^\alpha$ thereafter (left panel). A wider spread reduces the adverse selection costs of the market maker, and it also reduces her profits from trading with the price-sensitive uninformed traders. The reduction in adverse selection costs exceeds the reduction in these profits because she chooses the half-spread optimally. However, it is insufficient to compensate for the higher exposure to adverse selection and the reduction in profits from trading with uninformed traders, so the optimal performance of the market maker decreases with $\sigma^\alpha$ (right panel).

\section{Conclusions}
We study the provision of liquidity, informed trading, and the value of information within one equilibrium framework. The market maker is a monopolist who cannot distinguish informed orders from the orders of price-sensitive uninformed traders. The informed trader responds optimally to her quotes, and she anticipates his response when she sets her quotes and decides how much to pay for the signal. Two results illustrate the importance of studying these decisions in equilibrium. First, the market maker mitigates adverse selection costs without the signal when she skews her quotes with respect to her inventory because the trades of the informed trader then move the quotes against him. Thus, the inventory skew is an imperfect substitute for the signal. Second, when the market maker uses the signal, her quotes leak her information to the informed trader. When his own observation of the signal is noisier, he relies more on the information that her quotes reveal, and the price she is willing to pay for the signal decreases. In some cases, including the case in which he has no private information, the cost of the leak exceeds the benefit of better-informed quotes, and she prefers not to use the signal.\\

Our model rests on three simplifications that future work can relax. First, the market maker is a monopolist, and competition between market makers may change the value of the signal and the cost of the leak. Second, the market maker does not filter the signal from the fundamental value of the asset or from the order flow. Her quotes respond to trades only through the inventory skew, and a market maker who also learns from the order flow is a natural extension. Third, her quoting strategies are linear in the signal and in her inventory with constant coefficients, and richer strategies may allow her to use the signal while leaking less of her information.

\newpage
\section*{Comments}
For the purpose of open access, the authors have applied a CC BY public copyright licence to any author accepted manuscript version arising from this submission.
\appendix
\section{Appendix}
\subsection{Proof of Proposition \ref{eq:variance OT}}
\label{sub:var order flow}
Define 
\begin{equation}
    \rho_{t,s} = \frac{e^{-\eta^Z\,|t-s|} - e^{-\eta^Z\,(t+s)}}{\sqrt{(1-e^{-2\,\eta^Z\,t})\,(1-e^{-2\,\eta^Z\,s})}}\,.
\end{equation}
A short calculation shows that
\begin{equation}
\label{eq:var ot}
    \mathbb{E}[\mathcal{O}_T^2] = \int_0^T \, \int_0^T \Bigg( \frac{(\sigma^Z)^2}{\pi\,\eta^Z}\, \sqrt{(1-e^{-2\,\eta^Z\,t})\,(1-e^{-2\,\eta^Z\,s})}\, \Big(\sqrt{1-\rho_{t,s}^2} + \rho_{t,s}\,\arcsin{\rho_{t,s}}\Big)\Bigg)\, \d t\, \d s\,.
\end{equation}
To prove equation \eqref{eq:var ot}, we first recall the following well-known result.
\begin{theorem}
\label{thm:comput cov 1}
    Let $(X,Y)$ a bivariate Gaussian vector, with zero mean and covariance matrix $\Sigma$ given by
    $$\Sigma = 
    \begin{pmatrix}
        \sigma^2_X&\rho\,\sigma_X\,\sigma_Y\\
        \rho\,\sigma_X\,\sigma_Y&\sigma_Y^2
    \end{pmatrix}\,,$$
    then
    \begin{equation}
        \label{eq:abs cov X Y}
        \mathbb{E}\big[ |X\,Y| \big] = \sigma_X \, \sigma_Y \, \frac{2}{\pi}\,\Big(\sqrt{1-\rho^2}+\rho\,\arcsin{\rho}\Big)\,.
    \end{equation}
\end{theorem}
We use Theorem \ref{thm:comput cov 1} to obtain equation \eqref{eq:var ot}. First, we observe
$$\mathbb{E}\big[\mathcal{O}_T^2\big] =\mathbb{E}\Bigg[ \bigg(\int_0^T \,|Z_t|\,\d t\bigg)^2\Bigg] = \mathbb{E}\Bigg[ \int_0^T \,\int_0^T |Z_t\,Z_s|\,\d t\, \d s\Bigg] = \int_0^T \, \int_0^T\mathbb{E}\big[ |Z_t\,Z_s|\,\big] \,\d t\, \d s\,,$$
and letting $$\sigma_t^Z = \sigma^Z \, \sqrt{\frac{(1-e^{-2\,\eta^Z\,t})}{2\,\eta^Z}}\,,$$

we obtain 
$$\mathbb{E}\big[ \mathcal{O}_T^2\big] = \int_0^T \,\int_0^T \frac{(\sigma^Z)^2}{\pi\,\eta^Z}\,\sqrt{(1-e^{-2\,t\,\eta^Z})\,(1-e^{-2\,s\,\eta^Z})}\, \bigg( \sqrt{1-\rho_{t,s}^2}+\rho_{t,s}\,\arcsin{\rho_{t,s}}\bigg)\d t \,\d s\,.$$
Finally, using equation \eqref{eq:var ot} and Proposition \ref{eq:exp_order flow}, we obtain the result.

\subsection{Proof of Theorem \ref{thm:comp_stackel}}
\label{appendix:thm_stackel}
\begin{proof}
For the proof we consider $\beta^\alpha_t = 0$; the case $\beta^\alpha_t \neq 0$ is similar. We simplify the performance criterion of the market maker to obtain 
\begin{equation*}
    J^M(\beta^0) = \mathbb{E}\Bigg[\int_0^T \bigg((\delta_t^+ + \kappa\,\nu_t^+)\,\nu_t^+ + (\delta_t^+ + \kappa\,\nu_t^{U+})\,\nu_t^{U+} +(\delta_t^- + \kappa\,\nu_t^-)\nu_t^- + (\delta_t^- + \kappa\,\nu_t^{U-})\,\nu_t^{U-} -\alpha_t \, Q_t^U - \alpha_t\,Q_t^I\,  \bigg)\, \d t  \Bigg]\,.
\end{equation*}
Using the independence between $\process[W^\alpha]$ and $\process[W^Z]$, we have 
\begin{equation*}
    \mathbb{E}\bigg[\alpha_t \, \int_0^t Z_s \, \d s \bigg]\,=  \int_0^t \mathbb{E}\Big[\alpha_t \, Z_s  \Big]\, \d s = \int_0^t \mathbb{E}\bigg[\int_0^t \sigma^\alpha \, e^{-\eta^\alpha\,(t-u)}\, \d W_u^\alpha \, \int_0^s \sigma^Z \, e^{-\eta^Z\, (s-u)}\,\d W_u^Z \bigg]\, \d s = 0\,.
\end{equation*}
We replace $\delta_t^{\pm}$ by $\beta^0$, and replace  $\nu_t^{\pm}\,,\nu_t^{U,\pm}$ by their respective expressions. It remains to compute 
\begin{align}
    \mathbb{E}[\nu_t^\pm]\,,\quad \mathbb{E}[\nu_t^{U\pm}]\,,\quad
    \mathbb{E}[(\nu_t^\pm)^2]\,,\qquad \mathbb{E}[(\nu_t^{U,\pm})^2]\,,\quad \int_0^t \mathbb{E}\big[\alpha_t \, (\nu_s^+ - \nu_s^-)\big]\, \d s\,.
\end{align}
We recall that $(\alpha_t \, e^{\eta^\alpha\,t})_{t \in \mfT}$ is a $\mathcal{F}$--martingale, then $\hat{\alpha}_t = \mathbb{E}_t[ \int_t^T \alpha_s \, \d s ] = \alpha_t \, F(t)$, and we define $\varphi^\sigma$ the density function of the Gaussian with zero mean and variance $\sigma^2$. For simplicity, we denote by $(v^\alpha_t)^2$ the variance of $\alpha_t$ and by $(v^Z_t)^2$ the variance of $Z_t$. Using the symmetry of the Gaussian distribution, it follows that
\begin{align*}
\mathbb{E}[\nu_t^+]& = \frac{1}{2\,\kappa} \, \mathbb{E} \Big[ \max \big(-\beta^0 + \alpha_t \, F(t),0 \big) \Big]\\
    &= \frac{1}{2\,\kappa}\, \Bigg(\int_{\frac{\beta^0}{F(t)}}^\infty (-\beta^0 + F(t)\, x)\, \varphi^{v^\alpha_t}(x)\, \d x \Bigg) =\frac{1}{2\,\kappa}\, \Bigg( -\beta^0 \,\int_{\frac{\beta^0}{v^\alpha_t\, F(t)}}^\infty \varphi(x) \, \d x+ v^\alpha_t \, F(t) \,\int_{\frac{\beta^0}{v^\alpha_t\, F(t)}}^\infty x\, \varphi(x)\, \d x \Bigg)\\
    & =\frac{1}{2\,\kappa}\, \Bigg( -\beta ^0 \, \Phi \bigg(-\frac{\beta^0}{v^\alpha_t\,F(t)}\bigg) + v^\alpha_t \, F(t)\, \varphi \bigg(\frac{\beta^0}{v^\alpha_t\, F(t)} \bigg) \Bigg),\\
\mathbb{E}[\nu_t^-]& = \frac{1}{2\,\kappa}\, \mathbb{E} \Big[ \max \big(-\beta^0 - \alpha_t \, F(t),0 \big) \Big]\\
    & = \frac{1}{2\,\kappa}\, \Bigg(-\beta^0 \, \Phi \bigg(-\frac{\beta^0}{v^\alpha_t\,F(t)}\bigg) + v^\alpha_t\, F(t)\, \varphi \bigg(\frac{\beta^0}{v^\alpha_t\, F(t)} \bigg) \Bigg)\,,
\end{align*}
and
\begin{align*}
    \mathbb{E}[\nu_t^{U+}] &= \mathbb{E}\Big[\max\big(0,Z_t \big)\Big] 
     = \int_0^\infty x \, \varphi^{v^Z_t}(x) \, \d x
    = \frac{v^Z_t}{\sqrt{2\,\pi}}\,,\\
\mathbb{E}[\nu_t^{U-}] &=- \mathbb{E}\Big[\min\big(0,Z_t \big)\Big] 
    = \frac{v^Z_t}{\sqrt{2\,\pi}}\,.
\end{align*} Similarly, we have that
\begin{align*}
    \mathbb{E}\Big[(\nu_t^+)^2 \Big]& = \frac{1}{4\,\kappa^2}\, \mathbb \mathbb{E} \Big[ \max \big(-\beta^0 + \alpha_t \, F(t),0 \big) ^2\Big]\\
    & = \frac{1}{4\, \kappa^2}\, \Bigg( (\beta^0)^2 \, \Phi \bigg(-\frac{\beta^0}{F(t)\,v^\alpha_t} \bigg) + F(t)^2 \, (v^\alpha_t)^2 \, \frac{\beta^0}{F(t)\, v^\alpha_t}\, \varphi\bigg( \frac{\beta^0}{F(t)\,v^\alpha_t}\bigg)   \\
    &\qquad\,\qquad\,\qquad\,\qquad\,\qquad\,\qquad\,+ F(t)^2 \, (v^\alpha_t)^2\, \Phi \bigg(-\frac{\beta^0}{F(t)\,v^\alpha_t}\bigg) -2 \, \beta^0 \, F(t)\, v^\alpha_t \, \varphi \bigg( \frac{\beta^0}{F(t)\, v^\alpha_t}\bigg) \Bigg)\\
    & = \frac{1}{4\,\kappa^2}\,\Bigg((\beta^0)^2 \, \Phi \bigg(-\frac{\beta^0}{F(t)\,v^\alpha_t} \bigg) - F(t) \, v^\alpha_t \, \beta^0\, \varphi\bigg( \frac{\beta^0}{F(t)\,v^\alpha_t}\bigg) + F(t)^2 \, (v^\alpha_t)^2\, \Phi \bigg(-\frac{\beta^0}{F(t)\,v^\alpha_t}\bigg)   \Bigg)\,,\\
\mathbb{E}\Big[(\nu_t^-)^2 \Big]& = \frac{1}{4\,\kappa^2}\, \mathbb \mathbb{E} \Big[ \max \big(-\beta^0 - \alpha_t \, F(t),0 \big) ^2\Big]\\
    & = \frac{1}{4\,\kappa^2}\,\Bigg((\beta^0)^2 \, \Phi \bigg(-\frac{\beta^0}{F(t)\,v^\alpha_t} \bigg) - F(t) \, v^\alpha_t \, \beta^0\, \varphi\bigg( \frac{\beta^0}{F(t)\,v^\alpha_t}\bigg) + F(t)^2 \, (v^\alpha_t)^2\, \Phi \bigg(-\frac{\beta^0}{F(t)\,v^\alpha_t}\bigg)   \Bigg)\,,
\end{align*}
and 
\begin{align*}
    \mathbb{E}\Big[(\nu_t^{U+})^2\Big] &= \mathbb{E}\Big[ \max(0,Z_t)^2 \Big] = \int_0^\infty x^2 \, \varphi^{v^Z_t}(x)\, \d x =(v^Z_t)^2 \, \int_0^\infty x^2 \, \varphi(x)\, \d x = (v^Z_t)^2 \, \int_0^\infty \varphi(x)\, \d x = \frac{(v^Z_t)^2}{2}\,,\\
\mathbb{E}\Big[(\nu_t^{U-})^2\Big] &= \mathbb{E}\Big[ \min(0,Z_t)^2 \Big]  = \frac{(v^Z_t)^2}{2}\,.
\end{align*}
Lastly, we have 
\begin{align*}
  \mathbb{E}\big[ \alpha_t \, \nu_s^+\big] &=\frac{1}{2\, \kappa}\, \mathbb{E}\Big[ \alpha_t \, \max \big(0,-\beta^0 + F(s)\, \alpha_s \big) \Big] = \frac{1}{2\, \kappa} \, \mathbb{E}\Big[ \mathbb{E}[\alpha_t\,|\,\alpha_s]\, \max \big(0,-\beta^0 + F(s)\, \alpha_s \big) \Big] \\&= \frac{e^{-\eta^\alpha\,(t-s)}}{2\, \kappa}\, \mathbb{E}\Big[ \alpha_s \, \max \big(0,-\beta^0 + F(s)\, \alpha_s \big) \Big] = \frac{e^{-\eta^\alpha\,(t-s)}}{2\,\kappa}\, \int_{\frac{\beta^0}{F(s)}}^\infty x\,(-\beta^0 + F(s)\, x)\, \varphi^{v^\alpha_s}(x)\, \d x\\
  & = \frac{e^{-\eta^\alpha\,(t-s)}}{2\,\kappa}\, \int_{\frac{\beta^0}{F(s)\,v^\alpha_s}}^\infty v^\alpha_s\, x(-\beta^0 + F(s)\,v^\alpha_s\, x)\, \varphi(x)\, \d x \\&= \frac{v^\alpha_s\, e^{-\eta^\alpha\,(t-s)}}{2\,\kappa}\, \Bigg(-\beta^0 \, \int_{\frac{\beta^0}{F(s)\,v^\alpha_s}}^\infty x\, \varphi(x)\, \d x  + v^\alpha_s\, F(s)\,\int_{\frac{\beta^0_s}{F(s)\,v^\alpha_s}}^\infty x^2\, \varphi(x)\, \d x\Bigg)\\
 & = \frac{v^\alpha_s\, e^{-\eta^\alpha\,(t-s)}}{2\,\kappa}\, \Bigg(-\beta^0 \, \varphi \bigg(\frac{\beta^0}{F(s)\, v^\alpha_s} \bigg)  + \beta^0\, \varphi \bigg(\frac{\beta^0}{F(s)\, v^\alpha_s} \bigg) + F(s) \, v^\alpha_s\, \Phi\bigg(- \frac{\beta^0}{F(s)\, v^\alpha_s}\bigg)\Bigg)\\
 & =\frac{(v^\alpha_s)^2\, e^{-\eta^\alpha\,(t-s)}}{2\,\kappa}\, \Bigg(F(s)\, \Phi \bigg(-\frac{\beta^0}{F(s)\,v^\alpha_s} \bigg)\Bigg)\,,\\
\mathbb{E}\big[ \alpha_t \, \nu_s^-\big] &=\frac{1}{2\, \kappa}\, \mathbb{E}\Big[ \alpha_t \, \max \big(0,-\beta^0- F(s)\, \alpha_s \big) \Big] =-\frac{(v^\alpha_s)^2\, e^{-\eta^\alpha\,(t-s)}}{2\,\kappa}\, \Bigg(F(s)\, \Phi \bigg(-\frac{\beta^0}{F(s)\,v^\alpha_s} \bigg)\Bigg)\,.
 \end{align*}
Then, we obtain 
\begin{align*}
    \mathbb{E}\big[Q_t^I \, \alpha_t\big] = \int_0^t \mathbb{E}\big[\alpha_t \, (\nu_s^+ - \nu_s^-)\big]\, \d s = \int_0^t \frac{(v^\alpha_s)^2\,e^{-\eta^\alpha\,(t-s)}}{\kappa} \, F(s)\, \Phi\bigg(-\frac{\beta^0}{F(s)\,v^\alpha_s} \bigg) \, \d s\,.
\end{align*}
Finally, using $(v^\alpha_t)^2 = \mathbb{E}\big[\alpha_t^2\big]\,,(v^Z_t)^2 =V(t,\beta^0,\kappa)$, we obtain the result.\\

For the case $\beta^\alpha \neq 0$, we define $\F_t = F(t) - \beta^\alpha$, and we remark that $\F_t > 0$ leads to the same equations, and when $\F_t< 0$, we replace $\F_t$ by $-| \F_t |$ in the above equations. Finally, the case $\E \Big[ \alpha_t \, \max \big(0,-\beta^0 \pm \F_t \, \alpha_t \big) \Big]$ is solved similarly to the case $\mathbb{E} \Big [ \alpha_t \, \max \big(0,-\beta^0 \pm \F_s\, \alpha_s \big) \Big]$.
\end{proof}
\subsection{Explicit solution of the FBSDE system without half-spread}
\label{appendix:FBSDE sol}
In Theorem \ref{thm:comp_stackel} we fixed $\beta^Q = \xi^{I,M} = \phi^{I,M} = 0$ and $\beta^0 \geq 0$. Now, consider the case when $\beta^0 = 0$, and $(\beta^Q,\xi^{I,M},\phi^{I,M})\neq 0$. In this case, the FBSDEs system reads 

    \begin{equation}
        \begin{cases}
             &\nu_t^+ = \frac{1}{2\,\kappa} \, \big(-\Tilde{\delta}_t^+ + Y_t^I\big) \vee 0\,,\\
            &\nu_t^- = \frac{1}{2\,\kappa} \, \big(-\Tilde{\delta}_t^- - Y_t^I \big) \vee 0\,,\\
            & \d Y_t^I = (2\,\phi^I \, Q_t^I - \alpha_t) \, \d t + \d M_t^I\,,\qquad Y_T^I = - 2 \,\psi^I \, Q_T^I\,,\\
            &\d Q_t^I = (\nu_t^+ - \nu_t^-) \, \d t \,, \qquad Q_0^I = 0\,,\\
            &\d Q_t^U = (\nu_t^{U,+} - \nu_t^{U,-})  \, \d t \,,\qquad Q_0^U = 0\,.
        \end{cases}
    \end{equation}
where $$\tilde{\delta}_t^+ = - \tilde{\delta}_t^- = \beta^\alpha\,\alpha_t + \beta^Q\,Q_t^U\,.$$
Thus, we write $$\nu_t = \nu^+_t - \nu^-_t = \frac{1}{2\,\kappa}\,\big(Y_t^I - \beta^\alpha\,\alpha_t - \beta^Q\,Q_t^U\big)\,,$$
so the FBSDEs system becomes linear, and is written as 
    \begin{equation}
        \begin{cases}
        \label{eq:sol_FBSDE}
            & \d Y_t^I = (2\,\phi^I \, Q_t^I - \alpha_t) \, \d t + \d M_t^I\,,\qquad Y_T^I = - 2 \,\psi^I \, Q_T^I\,,\\
            &\d Q_t^I = \frac{1}{2\,\kappa}\,\big(Y_t^I - \beta^\alpha\,\alpha_t - \beta^Q\,Q_t^U\big)\, \d t \,, \qquad Q_0^I = 0\,,\\
            &\d Q_t^U = Z_t  \, \d t \,,\qquad Q_0^U = 0\,.
        \end{cases}
    \end{equation}
with $\process[Z]$ the OU process defined in \eqref{eq:UT_TS}. Using Section 2.6 in \cite{carmona2016lectures}, we have that there exists four functions $(p_t,q_t,r_t,s_t)$ solving the following coupled Riccati system
\begin{equation}
\label{eq:riccati}
    \begin{cases}
        &p'_t = 2\,\phi^I - \frac{p_t^2}{2\,\kappa}\,,\qquad p_T = -2\,\psi^I\,,\\
        &q'_t = \frac{\beta^Q}{2\,\kappa}\,p_t - \frac{p_t\,q_t}{2\,\kappa}\,,\qquad q_T = 0\,,\\
        &r'_t = -q_t + \eta^Z\,r_t - \frac{r_t\,p_t}{2\,\kappa}\,,\qquad r_T = 0\,,\\
        &s'_t= - 1 + \frac{\beta^\alpha}{2\,\kappa}\,p_t + \eta^\alpha\,s_t - \frac{s_t\,p_t}{2\,\kappa}\,,\qquad s_T = 0\,,
    \end{cases}
\end{equation}
and such that the adjoint process $\process[Y^I]$ is given by 
\begin{equation}
    Y_t^I = p_t\,Q_t^I + q_t\,Q_t^U + r_t\,Z_t + s_t\,\alpha_t\,.
\end{equation}
Finally, the optimal trading speeds of the informed trader are given by 
\begin{equation}
\label{eq:IT_TS_no_beta}
    \begin{cases}
        &\nu_t^+ = \frac{1}{2\,\kappa}\,\big(p_t\,Q_t^I + (q_t-\beta^Q)\,Q_t^U + r_t\,Z_t + (s_t-\beta^\alpha)\,\alpha_t \big) \vee 0\,,\\
        &\nu_t^- = \frac{1}{2\,\kappa}\,\big(-p_t\,Q_t^I + (\beta^Q-q_t)\,Q_t^U - r_t\,Z_t + (\beta^\alpha-s_t)\,\alpha_t \big) \vee 0\,.
    \end{cases}
\end{equation}

We are able to simplify the equation because
$$\nu_t =  \frac{1}{2\,\kappa}\,\big(p_t\,Q_t^I + (q_t-\beta^Q)\,Q_t^U + r_t\,Z_t + (s_t-\beta^\alpha)\,\alpha_t \big)\,,\qquad \d Q_t^I = \nu_t \,\d t\,,$$
so 
$$\d Q_t^I = \frac{1}{2\,\kappa}\,p_t\,Q_t^I\, \d t + \frac{1}{2\,\kappa}\,\big(q_t-\beta^Q)\,Q_t^U + r_t\,Z_t + (s_t-\beta^\alpha)\,\alpha_t \big)\d t\,.$$
By the variation of the constant we have that $\process[Q^I]$ is given by
\begin{equation}
    \label{eq:Q_var constant}
    Q_t^I = \int_0^t \exp \Big(\int_s^t \frac{p_u}{2\,\kappa}\, \d u \Big)\,\frac{1}{2\,\kappa}\,\big((q_s-\beta^Q)\,Q_s^U + r_s\,Z_s+(s_s-\beta^\alpha)\alpha_s\big)\d s\,.
\end{equation}
Finally, we characterize explicitly the informed trader's trading speeds $\eqref{eq:IT_TS_no_beta}$ using equation \eqref{eq:Q_var constant} and the system \eqref{eq:riccati}.
\subsection{Estimation of parameters and learning of controls}
\label{prop:empirical_justif}

The parameters of the signal and of the informed trader’s private observation $(\eta^\alpha,\sigma^\alpha,\varepsilon_I)$ are estimated before the beginning of the equilibrium trading window from a historical sample of the informed trader’s private signal
$$\alpha_t^{\varepsilon_I}=\alpha_t+\varepsilon_I W_t^{\varepsilon_I}\,,$$
 by the discrete time Kalman–Bucy filter and a maximum likelihood estimator, see Section A.8 in  \cite{barucci2026market} for additional details on the method. Similarly, before the beginning of the equilibrium trading window, the market maker estimates $(\eta^\alpha,\sigma^\alpha,\varepsilon_M)$ from her own private signal. \\

We assume that the informed trader knows the controls of the market maker. To motivate this assumption, the trading window $[0,T]$ should be interpreted as one representative trading episode after a sequence of similar historical episodes. At the beginning of the trading window, the market maker fixes a quoting policy $(\beta^0,\beta^\alpha,\beta^Q)$, chosen to maximize her performance while anticipating the informed trader’s optimal trading speeds under the true controls. The preceding episodes are viewed as learning episodes during which the informed trader progressively estimates the market maker’s quoting rule. At the beginning of the trading window, the estimation error is assumed to be negligible, so the controls are treated as known. More precisely, the informed trader estimates $\beta^\alpha$ by observing the skew $$K_t = \frac{1}{2}(\delta_t^+-\delta_t^-)= \beta^\alpha\,\hat{\alpha}_t^{\varepsilon_M} -\beta^Q \,Q_t^M\,,$$ and his private signal $\alpha_t^{\varepsilon_I}$, and computing the quadratic covariation of the skew, and the cross covariation of the two processes. That is, 
$$\mathfrak{X}_t = \frac{\d}{\d t}\langle K\rangle_t= (\beta^\alpha)^2\,
b(t)^2\big((\sigma^\alpha)^2+\varepsilon_M^2\big)\,,
\qquad b(t)=\frac{(\sigma^\alpha)^2-\eta^\alpha P_t^{\varepsilon_M}}
{(\sigma^\alpha)^2+\varepsilon_M^2}\,,$$
and 
$$\mathfrak{Y}_t = \frac{\d }{\d t}\langle K\,,\alpha^{\varepsilon_I} \rangle_t = \beta^\alpha\, (\, \sigma^\alpha)^2\,
 b(t)\,.$$
Then, we obtain that 
$$\frac{\mathfrak{X}_t}{\mathfrak{Y}_t^2} = \frac{\big((\sigma^\alpha)^2+\varepsilon_M^2\big)}{(\sigma^\alpha)^4}\,,$$
from which the informed trader recovers the value of  $\varepsilon_M$ because $\sigma^\alpha$ has been previously estimated. Indeed, the division by $b$ is well defined from Lemma \ref{lemma:filtr}.\footnote{In the limit case where $\varepsilon_M = 0$, the computation of $\mathfrak{X}_t$ and $\mathfrak{Y}_t$ simplifies because $\hat{\alpha}^{\varepsilon_M}_t$ becomes $\alpha_t$. In the case where $\varepsilon_I = +\infty$, the process $\process[\alpha^{\varepsilon_I}]$ is ill-defined so the standard techniques cannot be used. However, computing $\frac{\mathfrak{X}_t}{\mathfrak{X}_0}=\bigg(\frac{(\sigma^\alpha)^2 - \eta^\alpha\, P_t^{\varepsilon_M}}{(\sigma^\alpha)^2}\bigg)^2$ identifies $\varepsilon_M$ through $P_t^{\varepsilon_M}$ because the informed trader estimates $(\eta^\alpha, \sigma^\alpha)$ by maximum likelihood estimation using the asset price $\process[S]$. Consequently, from $\mathfrak{X}_t$ and $\varepsilon_M$, the informed trader backtracks $\beta^\alpha$.} Once $\varepsilon_M$ is observed, $b$ is observed too, and so the informed trader recovers $\beta^\alpha$ from $\mathfrak{Y}_t$. Finally, $\beta^Q$ is observed by computing the covariance between $\process[Q^U]$ and $\process[K]$. Indeed, $\text{cov}(Q_t^U,K_t) = -\beta^Q \,\text{cov}(Q_t^M,Q_t^U)$ so the informed trader backtracks $\beta^Q$ from calculation. This justifies the \textit{a priori} knowledge of the controls of the market maker, and of the value of $\varepsilon_M$ by the informed trader.

\subsection{Leakage of information without half-spread}
\label{appendix:leakage}
Here, we extend the study in Subsection \ref{sub:info_leakage} to the leakage of information from the market maker to the informed trader. We focus on the case when the half spread control $\beta^0$ is zero and the market maker skews with respect to her inventory $\beta^Q > 0$. Lastly, we restrict ourselves to the case where the informed trader does not have a private information, i.e., the case $\varepsilon_I \rightarrow \infty$. Following the result of Proposition \ref{prop:vareps}, the informed trader's estimate of the signal becomes $\hat{\alpha}_t^I = \hat{\alpha}_t^{\varepsilon_M}\,\mathds{1}_{\beta^\alpha>0}$, i.e., the informed trader only gets information of the signal when the market maker skews her quotes with respect to her estimate $\process[\hat{\alpha}^{\varepsilon_M}]$. In this case, the filtration of the informed trader becomes $\mathcal{F}_t^I = \sigma\big((Z_u)_{u\leq t}\big)$ when $\beta^\alpha =0$, and  $\mathcal{F}_t^I = \sigma\big((Z_u,{\alpha}_u^{\varepsilon_M})_{u\leq t}\big)$ when $\beta^\alpha >0$. Recall the dynamics of $\process[\hat{\alpha}^{\varepsilon_M}]$
$$d \hat{\alpha}_t^{\varepsilon_M} = -\eta^\alpha\,\hat{\alpha}^{\varepsilon_M}_t \, \d t + \underbrace{\frac{(\sigma^\alpha)^2 -\eta^\alpha\,P_t^{\varepsilon_M}}{(\sigma^\alpha)^2 + {\varepsilon_M}^2}}_{b(t)}\, \big( \d \alpha_t^{\varepsilon_M} + \eta^\alpha\,\hat{\alpha}^{\varepsilon_M}_t\,\d t\big)\,,$$
where $P^{\varepsilon_M}$ follows 
$$\frac{\d P_t^{\varepsilon_M}}{\d t} = -2\,\eta^\alpha\,P_t^{\varepsilon_M} + (\sigma^\alpha)^2 - \frac{\big((\sigma^\alpha)^2 - \eta^\alpha\,P_t^{\varepsilon_M}\big)^2}{(\sigma^\alpha)^2 + \varepsilon_M^2}\,,$$
and, by Lemma \ref{lemma:filtr}, $b(t) > 0$ for all $t \in [0,T]$. Moreover, the innovation process $\d I_t =\d \alpha_t^{\varepsilon_M} + \eta^\alpha\,\hat{\alpha}^{\varepsilon_M}_t\,\d t$ is a $\sigma\big((\alpha^{\varepsilon_M}_u)_{u \leq t}\big)$ Brownian motion, with instantaneous variance $\big((\sigma^\alpha)^2 + \varepsilon_M^2\big)\,\d t$. By independence of the Brownian motions, $(W_t^Z,{I}_t)_{t \in \mfT}$ is also a $\mathcal{F}_t^I$-Brownian motion. Consequently, we define $\tilde{I}_t = \frac{I_t}{\sqrt{(\sigma^\alpha)^2 + \varepsilon_M^2}}$, so $(W_t^Z,\tilde{I}_t)_{t \in \mfT}$ is a two dimensional standard $\mathcal{F}^I_t$-Brownian motion, and $\sigma\big((W_u^Z,\tilde{I}_u)_{u \leq t}\big) = \mathcal{F}^I_t$. For $\beta^\alpha >0$, the FBSDEs system solved by the informed trader is 
    \begin{equation*}
        \begin{cases}
        \label{eq:sol_FBSDE_filtr}
            & \d Y_t^I = (2\,\phi^I \,Q_t^{I,\beta^\alpha} - \hat{\alpha}^{\varepsilon_M}_t) \, \d t + \d M_t^I\,,\qquad Y_T^I = - 2 \,\psi^I \, Q_T^{I,\beta^\alpha}\,,\\
            &\d Q_t^{I,\beta^\alpha} = \frac{1}{2\,\kappa}\,\big(Y_t^I - \beta^\alpha\,\hat{\alpha}^{\varepsilon_M}_t - \beta^Q\,Q_t^U\big)\, \d t \,, \qquad Q_0^I = 0\,,\\
            &\d Q_t^U = Z_t  \, \d t \,,\qquad Q_0^U = 0\,,
        \end{cases}
    \end{equation*}
    where $\process[M^I]$ is an $\process[\mathcal{F}^I]$-martingale. Using Section 2.6 in \cite{carmona2016lectures} we prove that there exists four functions $(p_t,q_t,r_t,s_t)$ solving the following coupled Riccati system
\begin{equation*}
\label{eq:riccati_fitr}
    \begin{cases}
        &p'_t = 2\,\phi^I - \frac{p_t^2}{2\,\kappa}\,,\qquad p_T = -2\,\psi^I\,,\\
        &q'_t = \frac{\beta^Q}{2\,\kappa}\,p_t - \frac{p_t\,q_t}{2\,\kappa}\,,\qquad q_T = 0\,,\\
        &r'_t = -q_t + \eta^Z\,r_t - \frac{r_t\,p_t}{2\,\kappa}\,,\qquad r_T = 0\,,\\
        &s'_t= - 1 + \frac{\beta^\alpha}{2\,\kappa}\,p_t + \eta^\alpha\,s_t - \frac{s_t\,p_t}{2\,\kappa}\,,\qquad s_T = 0\,,
    \end{cases}
\end{equation*}
such that the adjoint process $\process[Y^I]$ is given by 
\begin{equation*}
    Y_t^I = p_t\,Q_t^{I,\beta^\alpha} + q_t\,Q_t^U + r_t\,Z_t + s_t\,\hat{\alpha}^{\varepsilon_M}_t\,.
\end{equation*}
Finally, the optimal trading speeds of the informed trader are given by 
\begin{equation}
\label{eq:IT_TS_no_beta_filtr}
    \begin{cases}
        &\nu_t^+ = \frac{1}{2\,\kappa}\,\big(p_t\,Q_t^{I,\beta^\alpha} + (q_t-\beta^Q)\,Q_t^U + r_t\,Z_t + (s_t-\beta^\alpha)\,\hat{\alpha}^{\varepsilon_M}_t \big) \vee 0\,,\\
        &\nu_t^- = \frac{1}{2\,\kappa}\,\big(-p_t\,Q_t^{I,\beta^\alpha} + (\beta^Q-q_t)\,Q_t^U - r_t\,Z_t + (\beta^\alpha-s_t)\,\hat{\alpha}^{\varepsilon_M}_t \big) \vee 0\,.
    \end{cases}
\end{equation}
For $\beta^\alpha = 0$, the FBSDEs system reduces to 
 \begin{equation*}
        \begin{cases}
        \label{eq:sol_FBSDE_filtr_no_beta}
            & \d Y_t^I = 2\,\phi^I \, Q_t^{I,0} \, \d t + \d M_t^I\,,\qquad Y_T^I = - 2 \,\psi^I \, Q_T^{I,0}\,,\\
            &\d Q_t^{I,0} = \frac{1}{2\,\kappa}\,\big(Y_t^I - \beta^Q\,Q_t^U\big)\, \d t \,, \qquad Q_0^I = 0\,,\\
            &\d Q_t^U = Z_t  \, \d t \,,\qquad Q_0^U = 0\,.
        \end{cases}
    \end{equation*}
    Similarly, we obtain 
    \begin{equation*}
\label{eq:riccati_fitr_no_beta}
    \begin{cases}
        &p'_t = 2\,\phi^I - \frac{p_t^2}{2\,\kappa}\,,\qquad p_T = -2\,\psi^I\,,\\
        &q'_t = \frac{\beta^Q}{2\,\kappa}\,p_t - \frac{p_t\,q_t}{2\,\kappa}\,,\qquad q_T = 0\,,\\
        &r'_t = -q_t + \eta^Z\,r_t - \frac{r_t\,p_t}{2\,\kappa}\,,\qquad r_T = 0\,,\\
    \end{cases}
\end{equation*}
such that the adjoint process $\process[Y^I]$ is given by 
\begin{equation*}
    Y_t^I = p_t\,Q_t^{I,0} + q_t\,Q_t^U + r_t\,Z_t\,.
\end{equation*}
Finally, the optimal trading speeds of the informed trader are given by 
\begin{equation}
\label{eq:IT_TS_no_beta_filtr_no_beta}
    \begin{cases}
        &\nu_t^+ = \frac{1}{2\,\kappa}\,\big(p_t\,Q_t^{I,0} + (q_t-\beta^Q)\,Q_t^U + r_t\,Z_t \big) \vee 0\,,\\
        &\nu_t^- = \frac{1}{2\,\kappa}\,\big(-p_t\,Q_t^{I,0} + (\beta^Q-q_t)\,Q_t^U - r_t\,Z_t\big) \vee 0\,.
    \end{cases}
\end{equation}

We use equations \eqref{eq:IT_TS_no_beta_filtr} and \eqref{eq:IT_TS_no_beta_filtr_no_beta} to compute the shadow price of the signal as the noise level of the market maker’s private signal $\varepsilon_M$ increases. We find that the shadow price is zero for all values of $\varepsilon_M$. Therefore, when the market maker does not control the half-spread and the informed trader has no private information, it is always optimal for the market maker not to skew her quotes with respect to her estimate of the signal. Indeed, quoting according to $\hat{\alpha}^{\varepsilon_M}$ immediately reveals the market maker’s estimate through the quote skew, allowing the informed trader to recover the same information. In this setting, the information leakage dominates the benefit of using the signal, so that the market maker is better off ignoring it.

\newpage
\bibliographystyle{apalike}
\bibliography{references.bib}

\end{document}